\documentclass{article}

 \usepackage[main, final]{neurips_2026}

\usepackage[utf8]{inputenc} 
\usepackage[T1]{fontenc}    
\usepackage{hyperref}       
\usepackage{url}            
\usepackage{booktabs}       
\usepackage{amsfonts}       
\usepackage{nicefrac}       
\usepackage{microtype}      
\usepackage{xcolor}         
\usepackage[cmyk]{xcolor}
\usepackage{graphicx}
\usepackage{amsmath}
\usepackage{multirow}
\usepackage{subcaption}
\title{Attention–based Routing for Interpretable Multimodal Brain Encoding}

\author{%
  Pinyuan Feng, Ethan Hwang, Richard Antonello, Nikolaus Kriegeskorte, Hossein Adeli \\ \\
  Zuckerman Mind Brain Behavior Institute \\
  Columbia University \\
  New York, USA \\ \\
  \texttt{pf2477@columbia.edu}
}

\begin{document}

\maketitle

\begin{abstract}
Understanding how the brain processes information across sensory modalities in naturalistic settings remains a central challenge in cognitive computational neuroscience. Despite recent progress in multimodal brain encoding driven by the rapid advancement of deep learning, many existing approaches combine representations from pretrained modality-specific models using static aggregation or linear readouts, and therefore do not explicitly capture how information is selectively integrated across cortical regions. Here, we introduce \textbf{M}ulti-\textbf{M}odal \textbf{B}rain \textbf{E}ncoding with \textbf{A}ttention \textbf{R}outing  (\textbf{MM-BEAR}), a neural encoding framework that models multimodal integration as a routing problem. Building on the previously proposed BEAR brain-encoding framework, MM-BEAR introduces a cross-attention mechanism for multimodal stimuli, in which learnable parcel-level queries dynamically select and aggregate modality-specific representations from visual, auditory, and linguistic inputs. This design is not only parameter-efficient but also yields parcel-specific multimodal representations that support a flexible linear readout for predicting brain responses at various spatial resolutions. We evaluate MM-BEAR on naturalistic video-viewing data, including both in-distribution and out-of-distribution stimulus conditions. The model is able to accurately predict parcel-level and voxel-level fMRI responses and generalizes across stimulus distributions. Furthermore, the learned attention patterns provide a structured basis for analyzing modality integration across cortical parcels, linking parcel-specific routing profiles to established functional brain networks. Together, these results suggest that attention–based routing offers a principled computational framework for modeling multimodal integration in the human brain. Our code is available at \url{https://github.com/kriegeskorte-lab/multimodal_brain_encoder}.
\end{abstract}

\section{Introduction}

The human cortex does not respond uniformly to naturalistic audiovisual input. Different regions selectively process and combine visual, auditory, and linguistic information depending on their functional role, and the balance of modality contributions shifts dynamically across both regions and time \citep{huth2016natural,gao2023audiovisual,pushpita2025two}. Brain encoding models provide a computational framework for studying this organization by mapping stimulus representations to measured neural responses  \citep{Kriegeskorte2019enc_dec}. However, existing multimodal encoding approaches are typically formulated as feature-to-brain mapping models, in which representations from modality-specific encoders are combined through concatenation, static aggregation, or linear readouts, without explicitly modeling how different cortical regions selectively draw on information from different modalities \citep{dascoli2025tribetrimodalbrainencoder,schad2025vibevideoinputbrainencoder,eren2025multimodalrecurrentensemblespredicting,villanueva2025predictingbrainresponsesnatural}. More recently, cross-attention has emerged as a promising approach for achieving strong performance and interpretability in brain encoding \citep{adeli2023predicting,adeli2025transformer,hwang2026silico,feng2026multimodalccn} and decoding \citep{feng2026neuroadapter} by enabling flexible, content-dependent interactions between stimulus features and brain representations. 


Here, we extend this computational framework to the multimodal setting. We introduce \textbf{M}ulti-\textbf{M}odal \textbf{B}rain \textbf{E}ncoding with \textbf{A}ttention–based \textbf{R}outing (\textbf{MM-BEAR}), a neural encoding framework that models multimodal integration through learnable parcel-specific queries that dynamically select and aggregate visual, auditory, and linguistic features extracted from pretrained modality-specific backbones. Within a shared context window, this design also allows each brain-ROI query to learn which time points across all modalities and which spatial locations within visual inputs are most relevant for predicting its response. This flexibility is consistent with evidence that sensory and higher-order information is integrated over heterogeneous timescales across cortical systems \citep{Hasson2008tmpwindows,Lerner2011topowindows,NormanHaignere2022multiscaletmp}. In evaluation, MM-BEAR is able to predict fMRI responses at both parcel and voxel resolutions and generalizes across in-distribution and out-of-distribution stimulus conditions. Beyond predictive performance, its learned attention patterns provide a structured basis for characterizing modality-specific routing profiles across brain regions and their correspondence with established functional brain networks.



\begin{figure*}[t!]
    \centering
    \includegraphics[width=1\textwidth]{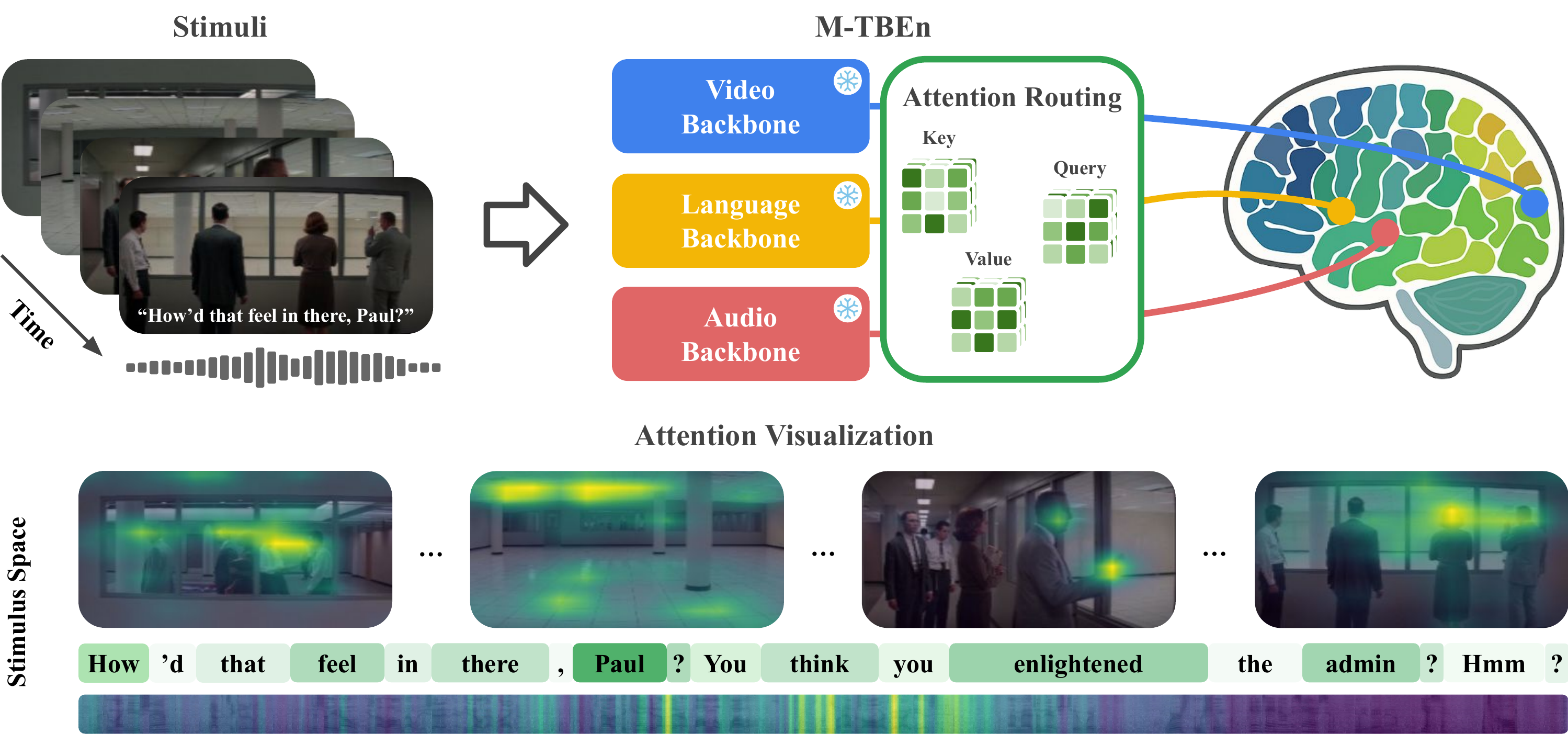}
    \caption{
    Overview of \textbf{MM-BEAR}, which models multimodal integration as an attention–based routing problem for brain encoding. The model produces parcel-specific multimodal representations for predicting fMRI responses, while learned routing patterns enable analysis of modality integration across cortical networks and projection of attention weights back to stimulus space.
    }
    \label{fig:teaser}
\end{figure*}

\section{Related Work}

\paragraph{Unimodal Brain Encoding.} Transformer–based encoders have established state-of-the-art performance in predicting brain responses to visual stimuli, with cross-attention mechanisms enabling dynamic, content–based routing of retinotopic features to category-selective cortical regions \citep{adeli2025transformer, adeli2023predicting, yu2025meta}. Learned parcel-level queries attend selectively to image patches relevant to each region's preferred content, yielding interpretable attention maps that reflect known functional organization and supporting in silico discovery of novel categorical selectivity across the whole brain \citep{hwang2025silico}. For auditory encoding, self-supervised speech models aligned with large-scale individual fMRI data predict responses across auditory cortex and generalize across naturalistic stimuli \citep{freteault2025alignment}. For language encoding, language model features have been shown to tile semantic maps across human cerebral cortex \citep{huth2016natural}. Despite this progress, unimodal models are fundamentally limited to single-modality inputs and cannot capture how the brain integrates information across modalities during naturalistic perception.

\paragraph{Multimodal Brain Encoding.} Recent progress in multimodal brain encoding has been driven largely by the Algonauts 2025 challenge \citep{gifford2025algonautsproject2025challenge}, which provided a large-scale naturalistic fMRI dataset with synchronized visual, auditory, and linguistic streams \citep{st2026cneuromod}. Top-performing models combine pretrained unimodal feature extractors and map their representations to parcel-level brain responses using transformer encoders or linear readouts \citep{dascoli2025tribetrimodalbrainencoder, schad2025vibevideoinputbrainencoder, eren2025multimodal}, predicting cortical responses at the level of 1,000 functional parcels. Voxel-level multimodal encoding has been explored using ridge regression on frozen multimodal model features \citep{oota2025multimodalbrainencodingmodels, dong2023vision}, and linear mappings from vision-language transformers have been shown to transfer across modalities \citep{tang2023brain}. However, these approaches combine modality representations through static aggregation without explicitly modeling how information is selectively routed across modalities at the level of individual cortical regions. Our approach addresses this limitation by introducing parcel-level cross-attention queries that dynamically select and aggregate modality-specific representations, enabling both fine-grained voxel-level prediction and interpretable analysis of modality routing profiles across cortical networks.



\section{Methods}
\label{methods}

\begin{figure*}[t!]
    \centering
    \includegraphics[width=1\textwidth]{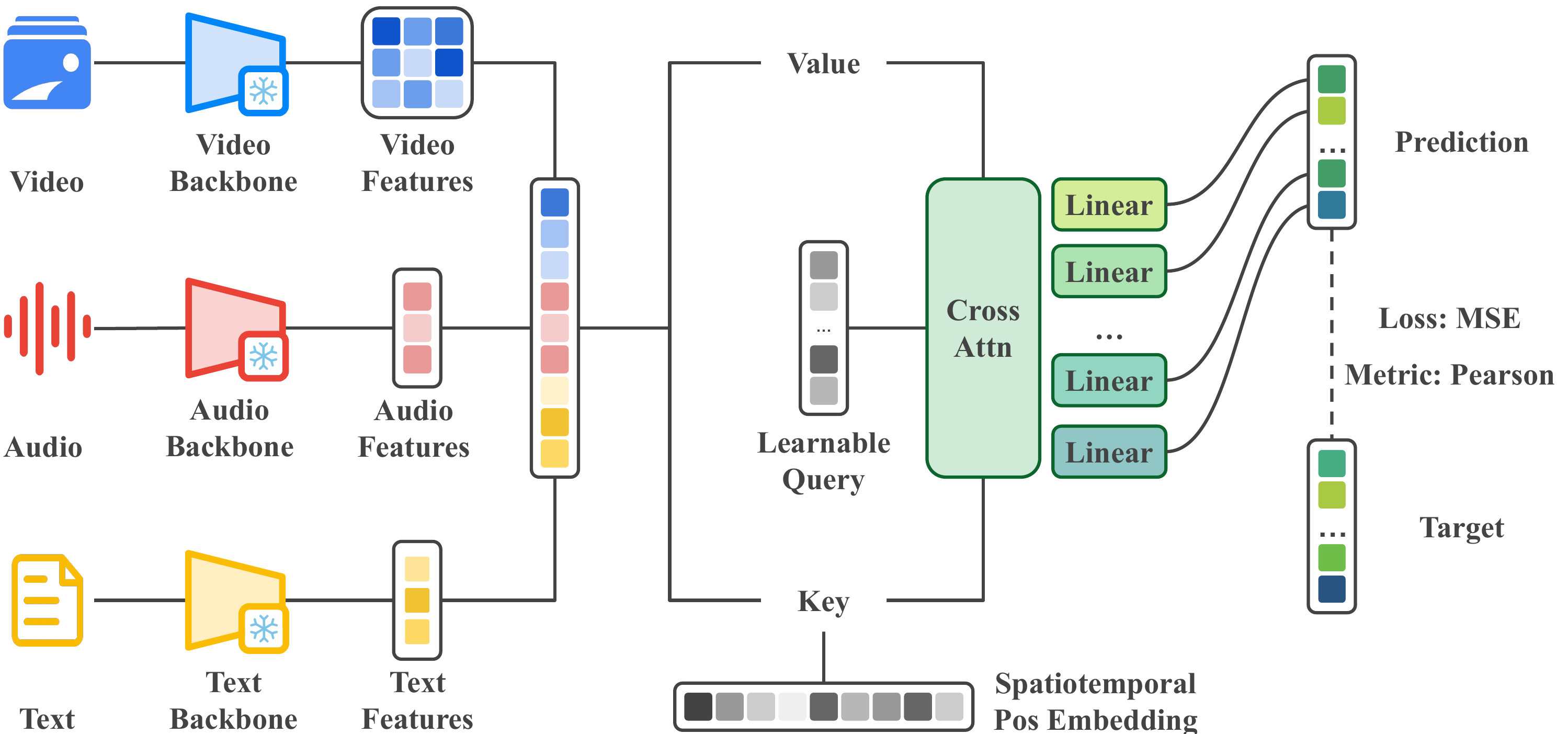}
    \caption{
    \textbf{MM-BEAR} Model Architecture.
    }
    \label{fig:mtben}
\end{figure*}

\subsection{Overview}
The task is to predict brain activity evoked by naturalistic audiovisual experience from multimodal sensory inputs. As illustrated in Figure~\ref{fig:mtben}, for each stimulus segment, we take as input (1) the video clip viewed by the participant, (2) the corresponding audio stream, and (3) aligned text transcripts.  We extract features using pretrained modality-specific foundation model backbones for vision, audio, and language. With these features, we model multimodal integration through an attention–based routing mechanism that produces parcel-specific multimodal embeddings, which are subsequently mapped to fMRI responses through linear readouts.

\subsection{Dataset Preparation}
The dataset is derived from the Courtois NeuroMod dataset \citep{boyle2020courtois}, which includes 3T fMRI recordings from subjects who viewed naturalistic audiovisual stimuli, including multiple seasons of the TV show \textit{Friends} and a set of movies, such as \textit{The Bourne Supremacy}, \textit{Hidden Figures}, \textit{Life} (a BBC nature documentary), and \textit{The Wolf of Wall Street}. Specifically, the stimulus streams include synchronized visual frames, audio waveforms, and time-stamped language transcripts, while neural responses consist of whole-brain fMRI time series preprocessed to the Montreal Neurological Institute (MNI) template \citep{brett2002MNI}. Consistent with the subset used in the Algonauts 2025 Challenge \citep{gifford2025algonautsproject2025challenge}, we use data from subjects 1, 2, 3, and 5 and train the model to predict parcel-averaged fMRI responses defined using the 1,000-parcel Schaefer atlas \citep{schaefer_local-global_2018} (see details in Appendix~\ref{appendix_schaefer_1000}). In addition to parcel-level prediction, we also evaluate the approach at the voxel level by training a separate readout to predict voxel-wise fMRI responses within the subject-specific brain mask. For each target fMRI time point, we extract stimulus features from a preceding temporal context window, ensuring that predictions rely only on sensory information available before the corresponding neural response. Video frames within the temporal window are temporally weighted using a Gaussian kernel to better align visual representations with the delayed hemodynamic response function (HRF), while audio signals are resampled to \(16\,\mathrm{kHz}\) prior to feature extraction. 

 
\subsection{Multimodal Brain Encoder with Attention Routing (MM-BEAR)}
\paragraph{Modality Representation Extraction.} 
Given a stimulus segment, visual frames, audio waveforms, and aligned text transcripts are independently processed to produce temporal sequences of high-dimensional embeddings for each modality. Because features extracted from different backbones reside in distinct feature spaces and dimensionalities, these feature embeddings are projected into a shared latent space of dimension \(D_{\text{latent}}\). A LayerNorm operation is subsequently applied to each projected embedding to stabilize optimization and align feature statistics across modalities. These features are then concatenated along the token dimension to form a unified multimodal sequence $X \in \mathbb{R}^{T \times D_{\text{latent}}}$, where $T=T_v+T_a+T_l$, which serves as input to the attention-routing module.

\begin{figure*}[t!]
    \centering
    \begin{subfigure}{0.45\textwidth}
        \centering
        \includegraphics[width=\linewidth]{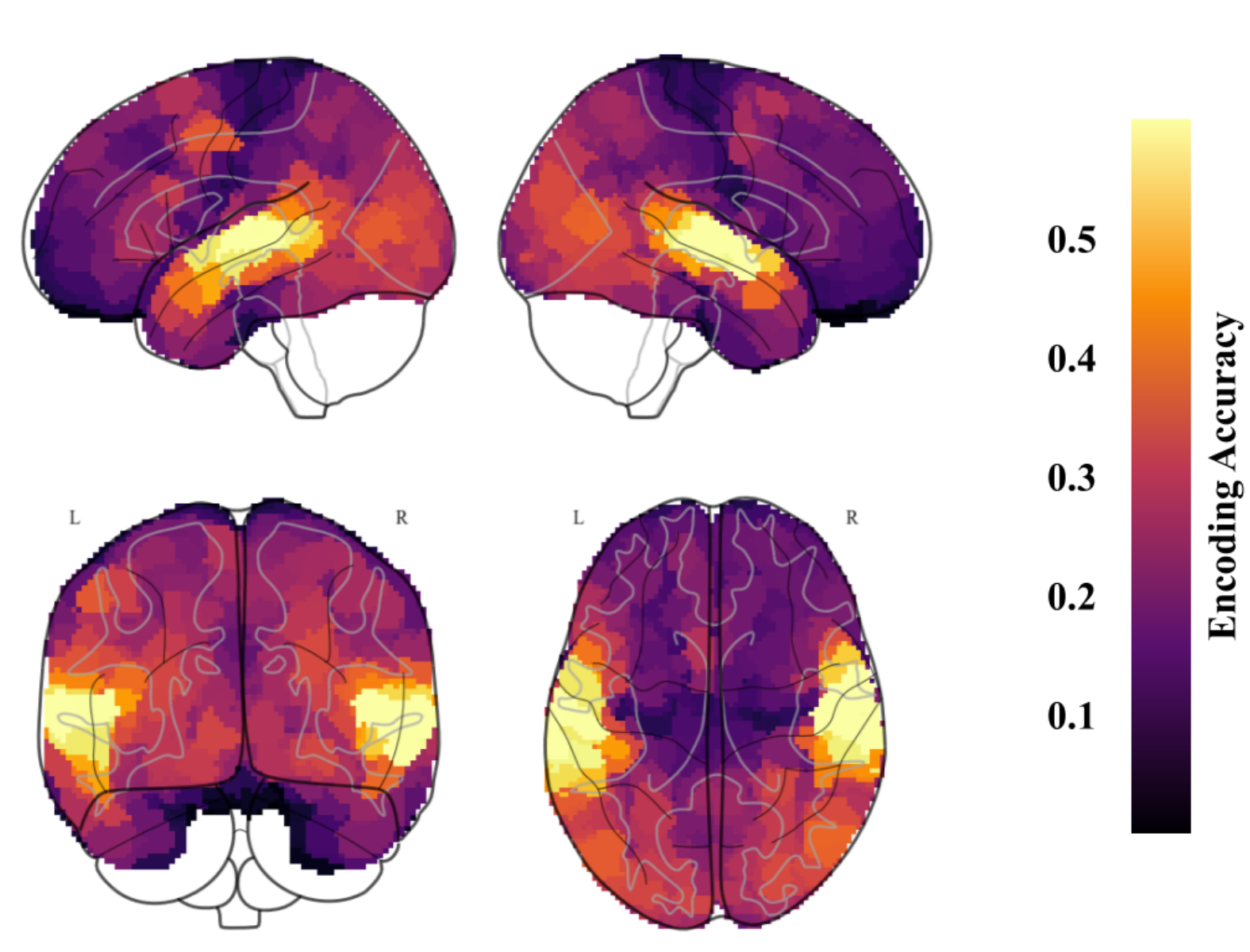}
        \caption{Parcel-level Performance ($\boldsymbol{r}_{\text{mean}}=0.172$)}
        \label{fig:left_panel}
    \end{subfigure}
    \hfill
    \begin{subfigure}{0.45\textwidth}
        \centering
        \includegraphics[width=\linewidth]{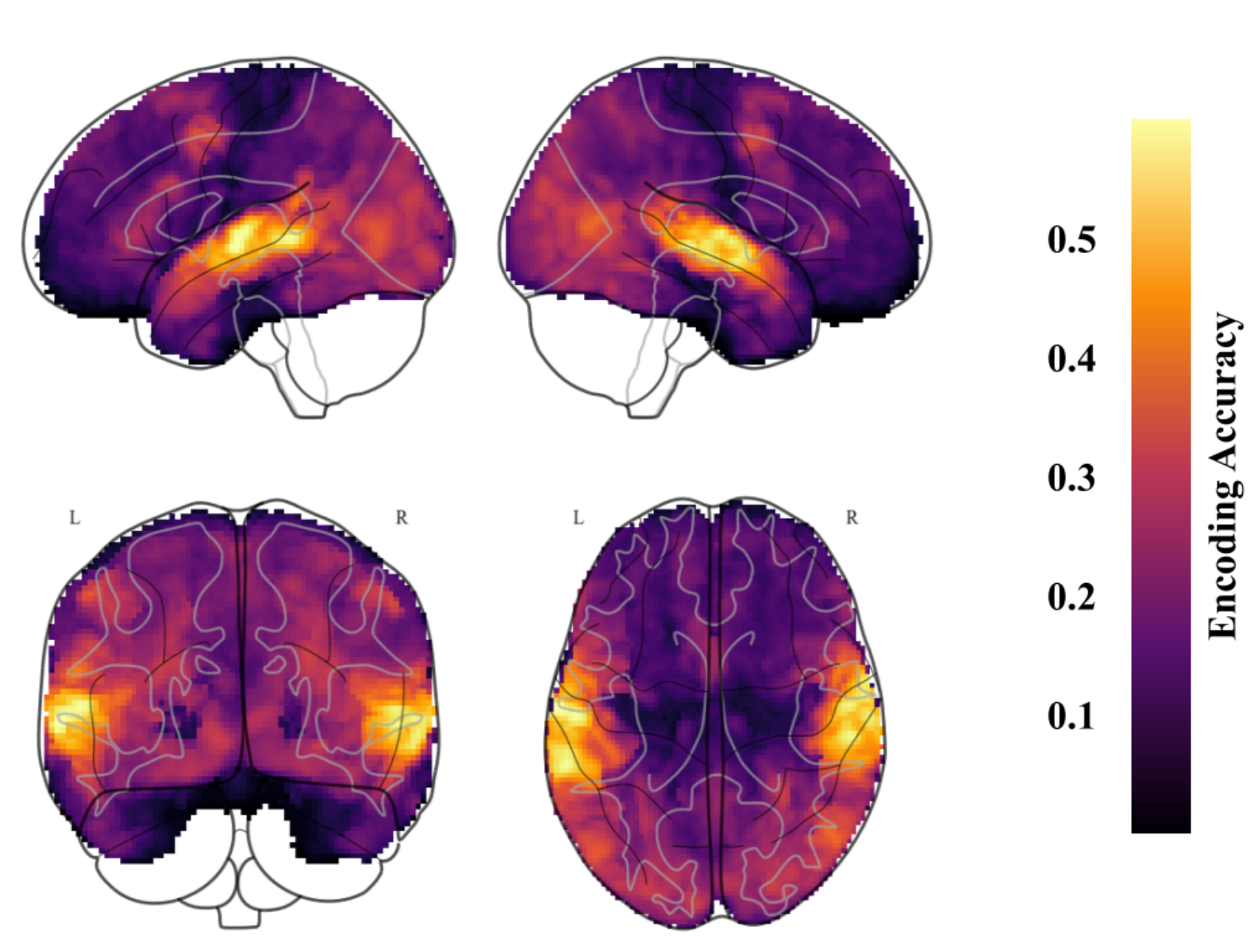}
        \caption{Voxel-level Performance ($\boldsymbol{r}_{\text{mean}}=0.129$)}
        \label{fig:right_panel}
    \end{subfigure}
    \caption{
    Comparison of encoding performance on the test set, averaged across subjects and evaluated at different spatial resolutions, for models using DINO, Whisper, and LLaMA backbones. For visualization, subject 1 is used as the reference space, and voxel-wise results are projected onto its shared voxel mask across subjects. Colorbars are uniformly scaled to $[0, 0.6]$ to allow direct visual comparison across panels.
    }
    \label{fig:encoding_atlas}
\end{figure*}

\paragraph{Attention Routing Mechanism.}
We formulate brain encoding as an attention–based routing problem in which learnable brain queries selectively aggregate information from multimodal sensory representations (see Appendix~\ref{appendix_task_formulation} for the formal problem formulation). Given a multimodal token sequence $X \in \mathbb{R}^{T \times D_{\text{latent}}}$, modality-specific positional embeddings are incorporated prior to attention routing to preserve temporal and spatial structure across modalities. Language and audio streams use learned one-dimensional positional embeddings to encode temporal order, while visual inputs use learned spatiotemporal embeddings that jointly encode frame indices and spatial patch locations. The resulting positional embeddings $P \in \mathbb{R}^{T \times D_{\text{latent}}}$ are incorporated into the key projections during cross-attention. We define a set of learnable brain queries $Q \in \mathbb{R}^{N \times D_{\text{latent}}}$, where $N$ denotes the number of brain parcels, with each query corresponding to a cortical parcel. Multimodal tokens are projected into key and value representations, while parcel queries are projected into query representations following the standard transformer attention projections. Under this routing mechanism, query–key similarity scores determine parcel-specific attention distributions over multimodal tokens, enabling each parcel query to dynamically aggregate information across modalities, space, and time. 

\paragraph{Linear Readout for ROI Predictions.}
The attention routing module produces parcel-specific multimodal embeddings
\(Z \in \mathbb{R}^{N \times D_{\text{latent}}}\),
where each embedding \(z_i\) corresponds to ROI \(i\). For parcel-level prediction, each parcel embedding is independently mapped to its corresponding fMRI response through a query-aligned linear readout with parcel-specific parameters, while for voxel-level prediction, each voxel inherits the routed embedding of its assigned parcel and applies a voxel-specific linear readout, where voxel \(v\) belongs to parcel \(i\). This formulation enables the same routed parcel representations to support prediction at multiple spatial resolutions through linear projections. 

\paragraph{Modality Dropout.}
Modality dropout is applied during training to improve robustness to degraded or missing sensory inputs (e.g., silent video or audio-only stimuli) and reduce reliance on any single modality. For each training sample, entire modality streams are independently masked with probability \(p\) prior to multimodal integration, while ensuring that at least one modality remains present. Additional implementation details and ablation analyses are provided in Appendix~\ref{appendix_modality_dropout_ablation}.

\begin{table}[t!]
\centering
\small
\caption{
\textbf{Parcel-level performance (Pearson's $\boldsymbol{r}$) across MM-BEAR and its unimodal variants}.
}
\label{tab:parcel_eval}

\begin{subtable}{\linewidth}
\centering
\caption{DINO / Whisper / LLaMA}
\begin{tabular}{c | cc | cccc}
\toprule
\textbf{Backbone} & \textbf{ID (Friends-S6)} & \textbf{OOD (Movie10)} 
& \textbf{Bourne} & \textbf{Figures} & \textbf{Life} & \textbf{Wolf} \\
\midrule
MM-BEAR & \textbf{0.272} & \textbf{0.172} & \textbf{0.160} & \textbf{0.222} & \underline{0.139} & \textbf{0.184} \\
Video-BEAR & 0.203 & 0.101 & 0.110 & 0.136 & 0.063 & 0.105 \\
Audio-BEAR & \underline{0.248} & \underline{0.162} & \underline{0.134} & \underline{0.209} & \textbf{0.152} & \underline{0.165} \\
Text-BEAR & 0.141 & 0.079 & 0.061 & 0.097 & 0.054 & 0.095 \\
\bottomrule
\end{tabular}
\end{subtable}

\begin{subtable}{\linewidth}
\centering
\caption{VideoMAE / Wav2Vec / DeBERTa}
\begin{tabular}{c | cc | cccc}
\toprule
\textbf{Backbone} & \textbf{ID (Friends-S6)} & \textbf{OOD (Movie10)} 
& \textbf{Bourne} & \textbf{Figures} & \textbf{Life} & \textbf{Wolf} \\
\midrule
MM-BEAR & \textbf{0.248} & \textbf{0.148} & \textbf{0.125} & \textbf{0.192} & \textbf{0.132} & \textbf{0.154} \\
Video-BEAR & 0.169 & 0.083 & 0.074 & 0.113 & 0.059 & 0.086 \\
Audio-BEAR & \underline{0.222} & \underline{0.120} & \underline{0.101} & \underline{0.155} & \underline{0.109} & \underline{0.124} \\
Text-BEAR  & 0.130 & 0.067 & 0.030 & 0.088 & 0.050 & 0.066 \\
\bottomrule
\end{tabular}
\end{subtable}
\end{table}

\begin{table}[t!]
\centering
\small
\caption{
\textbf{Voxel-level performance (Pearson's $\boldsymbol{r}$) across MM-BEAR and its unimodal variants.}
}
\label{tab:voxel_eval}

\begin{subtable}{\linewidth}
\centering
\caption{DINO / Whisper / LLaMA}
\begin{tabular}{c | cc | cccc}
\toprule
\textbf{Backbones} & \textbf{ID (Friends-S6)} & \textbf{OOD (Movie10)} 
& \textbf{Bourne} & \textbf{Figures} & \textbf{Life} & \textbf{Wolf} \\
\midrule
MM-BEAR & \textbf{0.203} & \textbf{0.129} & \textbf{0.117} & \textbf{0.173} & \underline{0.112} & \textbf{0.134} \\
Video-BEAR & 0.152 & 0.073 & 0.080 & 0.107 & 0.049 & 0.076 \\
Audio-BEAR & \underline{0.185} & \underline{0.120} & \underline{0.098} & \underline{0.160} & \textbf{0.115} & \underline{0.120} \\
Text-BEAR  & 0.106 & 0.057 & 0.039 & 0.073 & 0.042 & 0.070 \\
\bottomrule
\end{tabular}
\end{subtable}

\begin{subtable}{\linewidth}
\centering
\caption{VideoMAE / Wav2Vec / DeBERTa}
\begin{tabular}{c | cc | cccc}
\toprule
\textbf{Backbones} & \textbf{ID (Friends-S6)} & \textbf{OOD (Movie10)} 
& \textbf{Bourne} & \textbf{Figures} & \textbf{Life} & \textbf{Wolf} \\
\midrule
MM-BEAR & \textbf{0.187} & \textbf{0.112} & \textbf{0.087} & \textbf{0.146} & \textbf{0.100} & \textbf{0.108} \\
Video-BEAR & 0.128 & 0.062 & 0.057 & 0.087 & 0.046 & 0.062 \\
Audio-BEAR & \underline{0.169} & \underline{0.093} & \underline{0.076} & \underline{0.125} & \underline{0.087} & \underline{0.093} \\
Text-BEAR  & 0.129 & 0.086 & 0.069 & 0.119 & 0.076 & 0.084 \\
\bottomrule
\end{tabular}
\end{subtable}

\end{table}

\section{Experiments}
\label{experiments}

\subsection{Training and Evaluation Protocol}
Given that ground-truth fMRI responses for the official test set from Algonauts 2025 Challenge \citep{gifford2025algonautsproject2025challenge} are not publicly available, we constructed our own train/validation/test splits. Specifically, we trained on the first five seasons of Friends and validated on the sixth season to assess in-distribution generalization. We reserved the Movie10 dataset exclusively for testing to evaluate cross-dataset generalization to unseen movie stimuli. This protocol differs from the official challenge, which provides both Friends seasons 1–6 and Movie10 as training data and evaluates models on Friends season 7 and a separate set of out-of-distribution  movies. 



To predict each fMRI time point, stimulus features were extracted from the preceding 15 TRs ($\mathrm{TR}=1.49\,\mathrm{s}$). We used this causal temporal window as the default setting and examined the effects of varying the context length. As prior brain encoding approaches \citep{dascoli2025tribetrimodalbrainencoder,schad2025vibevideoinputbrainencoder} have also explored incorporating future stimulus context to account for broader temporal dependencies, we additionally evaluated noncausal windows that include future stimulus information (Appendix~\ref{appendix_context_ablations}).

Models were trained and evaluated separately for each subject. We additionally explored cross-subject training by jointly optimizing a shared attention-routing module across subjects while retaining subject-specific linear readout heads.  All models were trained for $10$ epochs using two NVIDIA L40 GPUs. We trained the model with a batch size of 24, using a cosine annealing scheduler to decay the learning rate from an initial $\alpha_\text{max}=1e-4$ to a minimum of $\alpha_\text{min}=1e-6$. The transformer decoder was configured with a hidden dimension of $D_{\text{hidden}}=768$, a feedforward dimension of $D_{\text{ff}}=1024$, a single decoder layer, $n_\text{heads}=16$ attention heads, and $n_\text{queries}=1000$ learnable queries corresponding to cortical parcels. To improve robustness, we applied modality dropout with a probability of $p=0.3$ during training, randomly masking entire modality inputs. All learnable parameters, including the ROI queries, positional embeddings, transformer decoder weights, and the linear readout, were optimized using a mean squared error objective between predicted and measured fMRI responses. Owing to the lightweight routing architecture design, trainable parameters comprise approximately \(1\%\) of the full model for parcel-routing configurations and \(10\%\) for voxel-routing configurations. A detailed parameter breakdown is provided in Appendix~\ref{appendix_model_size}. 

\subsection{Multimodal Backbone Variants}

We trained two variants of the proposed framework using different modality-specific foundation models to evaluate the effect of backbone selection on multimodal brain encoding. The first configuration employed DINO-v3 \citep{simeoni2025dinov3}\footnote{https://huggingface.co/facebook/dinov3-vitb16-pretrain-lvd1689m}, Whisper \citep{radford2022whisper}\footnote{https://huggingface.co/openai/whisper-small}, and LLaMA-3.2 \citep{grattafiori2024llama}\footnote{https://huggingface.co/meta-llama/Llama-3.2-1B} as the visual, audio, and language backbones, respectively, while the second configuration replaced these backbones with VideoMAE-v2 \citep{wang2023videomaev2}\footnote{https://huggingface.co/OpenGVLab/VideoMAEv2-Base}, W2v-BERT-2.0 \citep{2023wav2vecv2}\footnote{https://huggingface.co/facebook/w2v-bert-2.0}, and DeBERTa-v3 \citep{he2021debertav3}\footnote{https://huggingface.co/microsoft/deberta-v3-large} for the visual, audio, and language modalities, respectively. Unlike VideoMAE-v2, which directly models spatiotemporal video structure, DINO-v3 was applied independently to sampled video frames, where spatial patch embeddings from each frame were retained and concatenated along the temporal dimension to form visual tokens. 






\subsection{Causal Intervention}
To assess modality-specific contributions to neural response prediction, we performed causal intervention experiments by independently masking visual, auditory, or linguistic inputs during inference and measuring the resulting change in encoding performance relative to the fully multimodal version.

\subsection{Analysis of Attention Routing}


\paragraph{Parcel-level Routing Analysis.}
To complement the causal interventions that assess the model's predictive reliance on individual modalities, we analyzed internal attention patterns to characterize how multimodal information is selectively routed across cortical parcels, thereby probing a distinct aspect of the model. For each stimulus sample, the routing mechanism produces an attention matrix of shape \(N \times T\), representing parcel-to-token routing weights between \(N\) ROI queries and \(T\) multimodal tokens. Because the number of tokens varies across modalities, we first averaged attention weights across heads and tokens within each modality. The resulting scores were normalized across modalities and averaged across stimulus samples to obtain parcel-specific routing preference distributions. Based on these distributions, we quantified modality selectivity as one minus the normalized entropy, with higher values indicating stronger preference for a single modality (see Appendix \ref{appendix_modality_selectivity_formulation}). Separately, we computed relative routing preferences by subtracting the cortex-wide mean for each modality.


\paragraph{Stimulus-space Attention Interpretation}
Leveraging the structure of the attention mechanism, parcel-specific routing weights can be projected back into stimulus space to visualize how different cortical systems preferentially attend to modality-specific sensory content. Visual attention patterns were reconstructed using the native spatiotemporal organization of video tokens. Spatial patch tokens were reshaped into \(P \times P\) grids for each video frame, while non-spatial tokens, such as the CLS token, were excluded from visualization, because they summarize global information but do not correspond to fixed spatial patch locations. The resulting frame-wise attention maps were upsampled and smoothed onto the original movie frames, producing spatial heatmaps that highlight visually attended regions over time. Similarly, auditory routing patterns were visualized by projecting token attention onto the mel-spectrogram time axis through interpolation and temporal smoothing. Also, language token attention was aligned with transcript tokens after masking invalid tokenizer positions and removing special tokens, with token-wise attention rendered as intensity-weighted text highlights.

\begin{table}[t!]
    \centering
    \small
    \caption{\textbf{Comparison of multimodal fusion baselines.}}
    \label{tab:fusion_comparison}

    \begin{tabular}{ccccccc}
        \toprule
        & \multicolumn{2}{c}{\textbf{MM-BEAR}}
        & \multicolumn{2}{c}{\textbf{Transformer-Encoder}}
        & \multicolumn{2}{c}{\textbf{Concatenation-MLP}} \\
        \cmidrule(lr){2-3}
        \cmidrule(lr){4-5}
        \cmidrule(lr){6-7}

        \textbf{Subject}
        & \textbf{Friends-S6} & \textbf{Movie10}
        & \textbf{Friends-S6} & \textbf{Movie10}
        & \textbf{Friends-S6} & \textbf{Movie10} \\
        \midrule

        1 & 0.273 & 0.192 & 0.250 & 0.180 & 0.234 & 0.147 \\
        2 & 0.281 & 0.179 & 0.255 & 0.166 & 0.241 & 0.139 \\
        3 & 0.304 & 0.191 & 0.278 & 0.184 & 0.251 & 0.145 \\
        5 & 0.264 & 0.168 & 0.242 & 0.159 & 0.224 & 0.124 \\

        \midrule
        Avg.
        & \textbf{0.281} & \textbf{0.183}
        & 0.256 & 0.172
        & 0.238 & 0.139 \\
        \bottomrule
    \end{tabular}
    \vspace{-5pt}
\end{table}

\section{Results and Inferences}
\subsection{Attention Routing Provides Effective and Efficient Multimodal Fusion}
\label{parcel_voxel_eval}

We evaluated both parcel-level and voxel-level brain encoding performance. The best-performing checkpoint was selected using the in-distribution validation set (Friends-S6), and was subsequently evaluated on the out-of-distribution  Movie10 dataset. Visualizations of encoding performance projected onto the brain atlas are shown in Figure~\ref{fig:encoding_atlas}. Table~\ref{tab:parcel_eval} reports parcel-level results across MM-BEAR and unimodal variants, averaged over four subjects. Across both backbone configurations, the multimodal version consistently achieves the strongest performance under both in-distribution and out-of-distribution settings. Using DINO / Whisper / LLaMA backbones, the multimodal model attains the highest correlations on Friends-S6 (\(r=0.272\)) and Movie10 (\(r=0.172\)), substantially outperforming video-only and text-only baselines. Similar trends are observed for the VideoMAE / Wav2Vec / DeBERTa configuration. Consistent with parcel-level evaluation, multimodal routing achieves the best overall performance across both backbone settings and evaluation domains, despite generally lower correlations at the voxel level from Table~\ref{tab:voxel_eval}. Notably, across both settings, the multimodal version increases the number of input tokens without changing their dimensionality, keeping the cross-attention and subsequent linear projection modules parameter-matched with their unimodal counterparts, suggesting that multimodal routing effectively integrates information across modalities. Per-subject results are further provided in Appendices~\ref{appendix_parcel_eval_per_subject} and~\ref{appendix_voxel_eval_per_subject}. 



We extended our framework to cross-subject training, where the shared routing module was jointly optimized using data from all four subjects, while each subject-specific head mapped the learned representations to individual fMRI responses. Compared with subject-specific training, cross-subject training achieves relative improvements in mean parcel-level encoding performance of 3.3\% on Friends-S6 and 6.4\% on Movie10 based on DINO / Whisper / LLaMA backbones (Table~\ref{tab:fusion_comparison}), suggesting that shared training can benefit the learning of multimodal representations across subjects. To further evaluate the effectiveness of attention  routing, we compared MM-BEAR against two alternative multimodal fusion architectures: a Transformer-encoder baseline, following a commonly adopted approach in prior brain encoding studies \citep{dascoli2025tribetrimodalbrainencoder,schad2025vibevideoinputbrainencoder}, and a simpler Concatenation–MLP baseline. The former processes multimodal tokens through a Transformer encoder with a learnable CLS token (also see Figure~\ref{fig:appendix_model_baseline}), while the latter directly maps concatenated multimodal tokens to brain responses. For a controlled comparison, all models use the same pretrained backbones, matched context windows, and consistent training and evaluation protocols. Under these settings, MM-BEAR achieves higher parcel-level encoding performance on both Friends-S6 and Movie10 while requiring fewer trainable parameters. These findings support attention–based routing as an effective and efficient approach to multimodal fusion. Detailed baseline comparisons are provided in Appendix~\ref{appendix_cross_subj_baselines}.

\begin{table}[t!]
\centering
\small
\caption{
\textbf{Causal effect of modality removal on parcel-level and voxel-level encoding performance (Pearson’s $\boldsymbol{r}$).} 
Each value reports the change $\Delta$, averaged across subjects, in performance relative to the multimodal baseline after removing a single modality (video, audio, or text). Bold values denote the largest performance drop, while underlined values represent the second largest drop.
}
\label{tab:causal_intervention}

\begin{subtable}{\linewidth}
\centering
\caption{DINO / Whisper / LLaMA}
\begin{tabular}{c | c | c | cccc}
\toprule
\textbf{Group} & \textbf{Modality Removal} & \textbf{$\Delta$ OOD} 
& \textbf{$\Delta$ Bourne} & \textbf{$\Delta$ Figures} 
& \textbf{$\Delta$ Life} & \textbf{$\Delta$ Wolf} \\
\midrule

\multirow{3}{*}{Parcel}
& Video & \underline{-0.011} & \underline{-0.028} & \underline{-0.015} & 0.013 & \underline{-0.020} \\
& Audio & \textbf{-0.062} & \textbf{-0.047} & \textbf{-0.076} & \textbf{-0.079} & \textbf{-0.058} \\
& Text  & -0.002 & -0.001 & -0.002 & \underline{0.000} & -0.004 \\

\midrule

\multirow{3}{*}{Voxel}
& Video & \underline{-0.011} & \underline{-0.021} & \underline{-0.015} & 0.001 & \underline{-0.015} \\
& Audio & \textbf{-0.046} & \textbf{-0.034} & \textbf{-0.056} & \textbf{-0.060} & \textbf{-0.042} \\
& Text  & -0.002 & -0.001 & -0.002 & \underline{0.000} & -0.002 \\

\bottomrule
\end{tabular}
\end{subtable}

\begin{subtable}{\linewidth}
\centering
\caption{VideoMAE / Wav2Vec / DeBERTa}
\begin{tabular}{c | c | c | cccc}
\toprule
\textbf{Group} & \textbf{Modality Removal} & \textbf{$\Delta$ OOD} 
& \textbf{$\Delta$ Bourne} & \textbf{$\Delta$ Figures} 
& \textbf{$\Delta$ Life} & \textbf{$\Delta$ Wolf} \\
\midrule
\multirow{3}{*}{Parcel}
& Video & \underline{-0.019} & \underline{-0.020} & -0.025 & \underline{-0.017} & \underline{-0.021} \\
& Audio & \textbf{-0.032} & \textbf{-0.024} & \textbf{-0.033} & \textbf{-0.046} & \textbf{-0.033} \\
& Text  & -0.018 & -0.012 & \underline{-0.025} & -0.011 & -0.019 \\
\midrule
\multirow{3}{*}{Voxel}
& Video & \underline{-0.009} & \underline{-0.009} & \underline{-0.013} & \underline{-0.010} & -0.009 \\
& Audio & \textbf{-0.017} & \textbf{-0.011} & \textbf{-0.016} & \textbf{-0.028} & \textbf{-0.017} \\
& Text  & -0.008 & -0.003 & -0.013 & -0.006 & \underline{-0.009} \\
\bottomrule
\end{tabular}
\end{subtable}
\end{table}

\subsection{Causal Intervention Reveals Modality-Specific Contributions}
\label{causal_intervention}

To investigate the contribution of individual modalities to neural response prediction, we performed a causal intervention experiment. Performance differences are reported as \(\Delta r\), averaged across subjects, for both parcel-level and voxel-level prediction, as summarized in Table~\ref{tab:causal_intervention}. Detailed results are provided in Appendix~\ref{appendix_causal_intervention}. More negative values indicate larger decreases in prediction accuracy and therefore stronger dependence on the removed modality. 

Across both parcel-level and voxel-level evaluations, removing auditory inputs generally produces the largest performance drop, highlighting the importance of audio information for brain response prediction in this dataset. This observation is consistent with the strong unimodal performance of audio-only models observed in previous experiments (Section \ref{parcel_voxel_eval}) and findings from previous work \citep{dascoli2025tribetrimodalbrainencoder}. Removing visual inputs also substantially degrades performance, particularly for movie stimuli with rich dynamic scene content, while removing linguistic inputs produces comparatively smaller but still measurable effects. The two backbone configurations also exhibit different patterns of modality reliance, potentially reflecting differences in their learned feature representations. Meanwhile, removing visual tokens slightly improves performance on the \textit{Life} dataset for the DINO/Whisper/LLaMA configuration, which may be partially attributable to the modality dropout strategy used during training. Overall, these intervention results suggest that multimodal brain encoding under naturalistic viewing relies on complementary contributions from visual, auditory, and linguistic representations.

\begin{figure*}[t!]
    \centering

    \begin{subfigure}{0.54\textwidth}
        \centering
        \includegraphics[width=\linewidth]{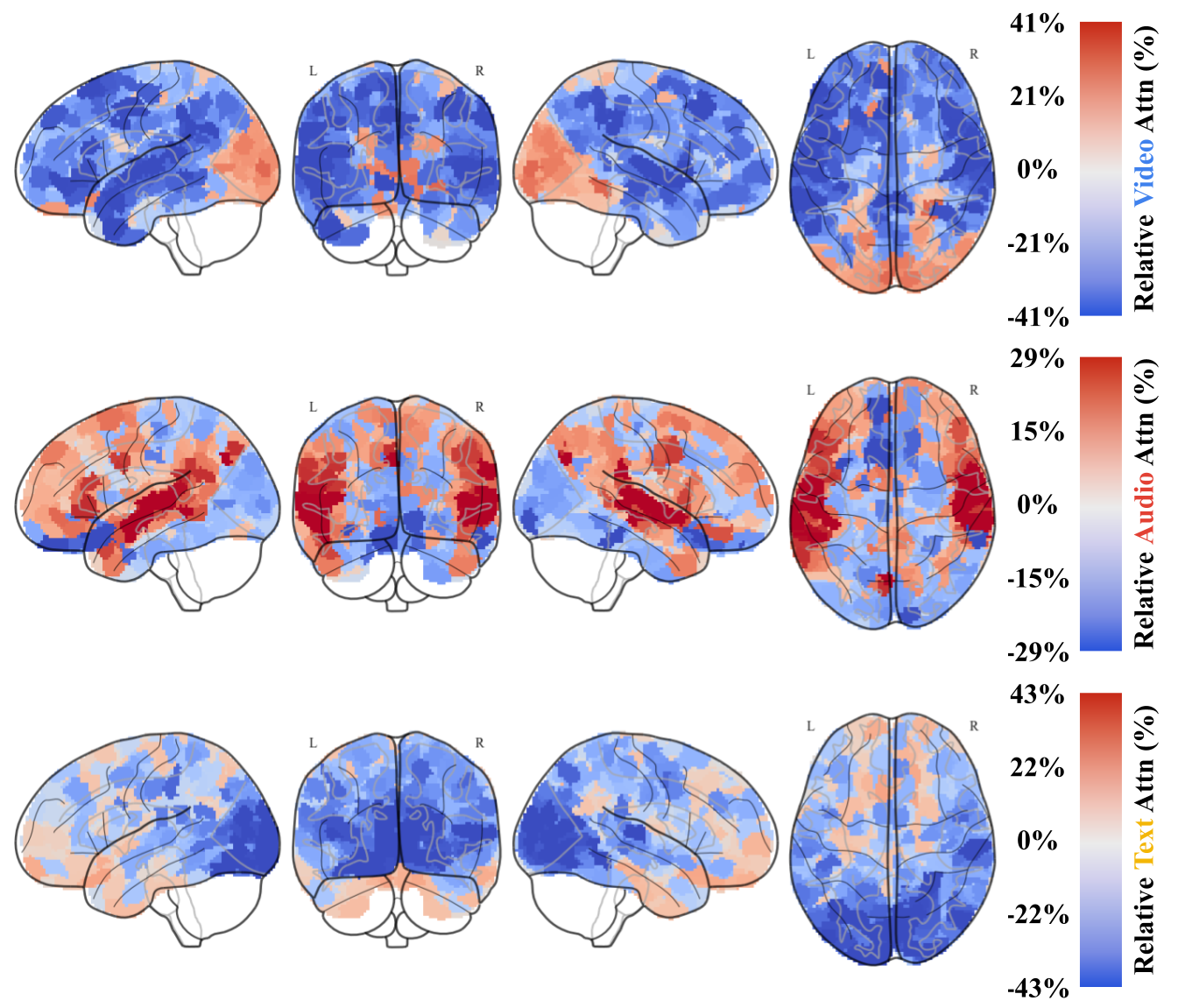}
        \caption{Parcel-wise Routing Maps}
        \label{fig:parcel_relative_attn_maps}
    \end{subfigure}
    \hfill
    \begin{subfigure}{0.45\textwidth}
        \centering
        \includegraphics[width=\linewidth]{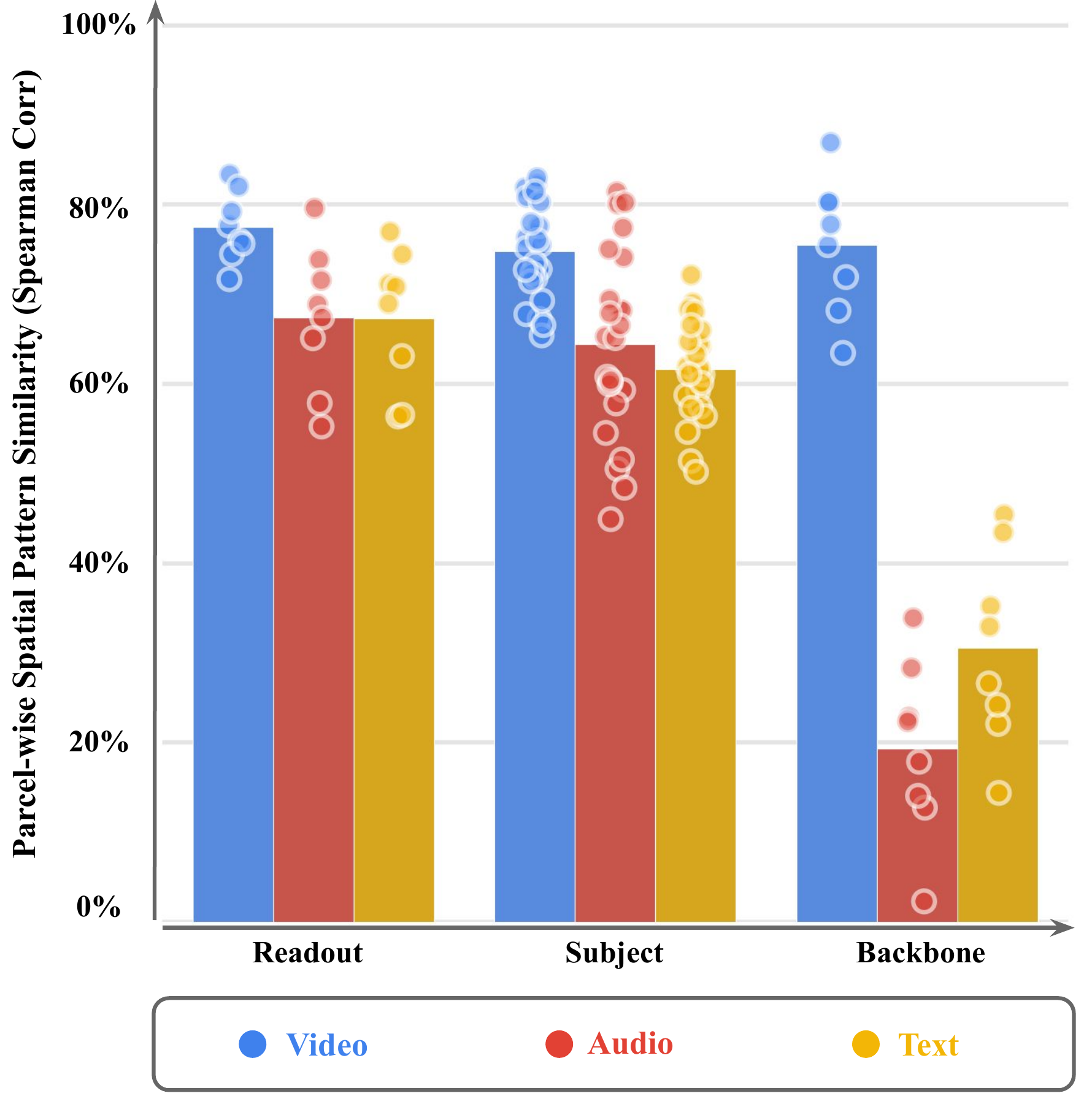}
        \caption{Spatial pattern similarity across conditions.}
        \label{fig:parcel_attn_pattern_similarity}
    \end{subfigure}
    \caption{
        Panel (a) shows the distribution of parcel-wise relative modality attention for video, audio, and text on the test set of Subject 1, computed using the DINO, Whisper, and LLaMA backbones. Positive values indicate stronger-than-average routing preference toward a modality; Panel (b) shows similarity of parcel-wise routing maps across conditions (readout, subject, backbone), quantified by Spearman correlation between parcel-wise routing maps. Points denote individual comparisons; bars indicate means. The horizontal line at $\boldsymbol{\rho}=0$ indicates chance-level agreement.
    }
        
    \label{fig:_relative_modality_attn}
\end{figure*}

\subsection{Attention Routing Exhibits Spatially Organized Multimodal Preferences}


\paragraph{Predictive Reliance versus Attention Routing.}
Modality-masking interventions and attention analysis probe distinct aspects of the model, where the former measures changes in predictive performance when a modality is removed, whereas the latter characterizes how attention is distributed across modalities and cortical parcels. Importantly, attention weights do not directly quantify predictive contributions, as the influence of attended tokens also depends on their value representations and downstream transformations. Therefore, the strong predictive reliance on auditory inputs observed in our intervention experiments does not necessarily imply uniformly audio-dominated attention routing. Indeed, as shown in Appendix~\ref{appendix_modality_selectivity}, attention distributions across both backbone configurations exhibit varying preferences for visual, auditory, and linguistic inputs rather than uniform auditory dominance. These findings suggest that, despite strong predictive reliance on auditory inputs, the model exhibits distinct modality-specific attention patterns across cortical parcels, motivating further investigation into their spatial correspondence with canonical functional brain networks.

\paragraph{Spatial Organization of Routing Preferences.}
Routing preferences exhibit clear spatial organization across the cortex. As shown in Figure~\ref{fig:parcel_relative_attn_maps}, different cortical parcels preferentially attend to visual, auditory, or linguistic information to varying degrees, indicating heterogeneous multimodal routing behavior across brain regions.  To further characterize this organization, we examine the correspondence between routing preferences and canonical functional brain networks defined by the Yeo 7 atlas \citep{ThomasYeo2011}. As shown in Figure~\ref{fig:appendix_spatial_alignment} (Appendix~\ref{appendix_attn_routing_networks}), visual routing exhibits strong spatial alignment with the visual network (Spearman \(\rho=0.55\)), with additional preferences in dorsal attention regions. This pattern is consistent with previous silent-movie studies reporting functional coupling between visual and dorsal attention areas \citep{Pamilo2012}. Auditory routing shows relatively stronger alignment with the default-mode network (\(\rho=0.29\)), matching prior findings implicating this network in auditory narrative comprehension and the integration of semantic information over extended timescales \citep{Binder2009,Binder2011,Simony2016,Yang2023}. Meanwhile, linguistic routing indicates greater alignment with the limbic network (\(\rho=0.28\)). This association may be related to previous evidence suggesting that limbic regions participate in an extended default-network system involved in social, linguistic, and affective processing \citep{Girn2024}. Together, these observations suggest that learned modality-specific routing preferences exhibit spatial correspondence with established functional brain organization, providing a neuroscientifically plausible interpretation of the attention patterns.



\begin{figure*}[t!]
    \centering
    \includegraphics[width=0.99\textwidth]{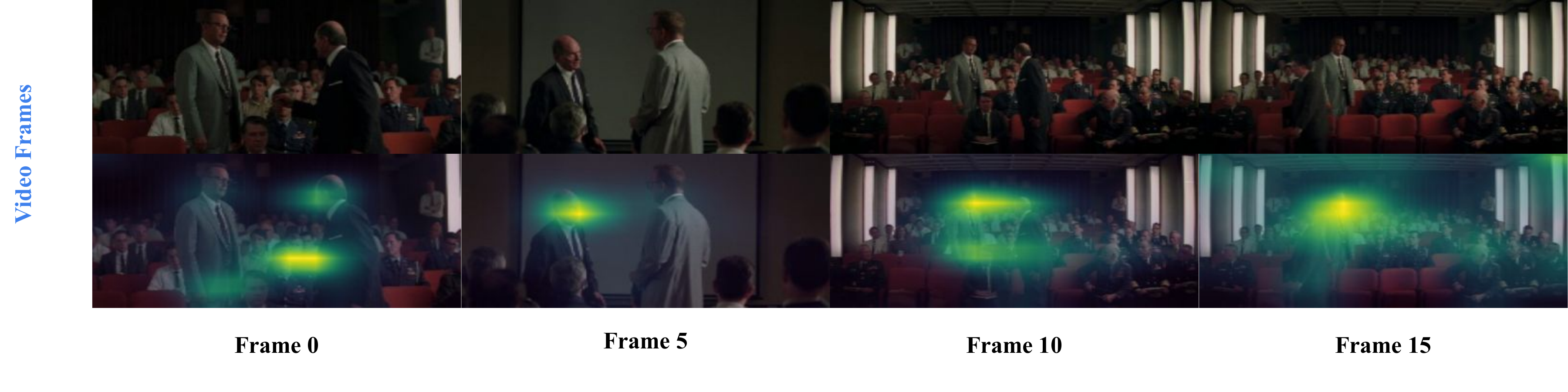}
    \includegraphics[width=0.99\textwidth]{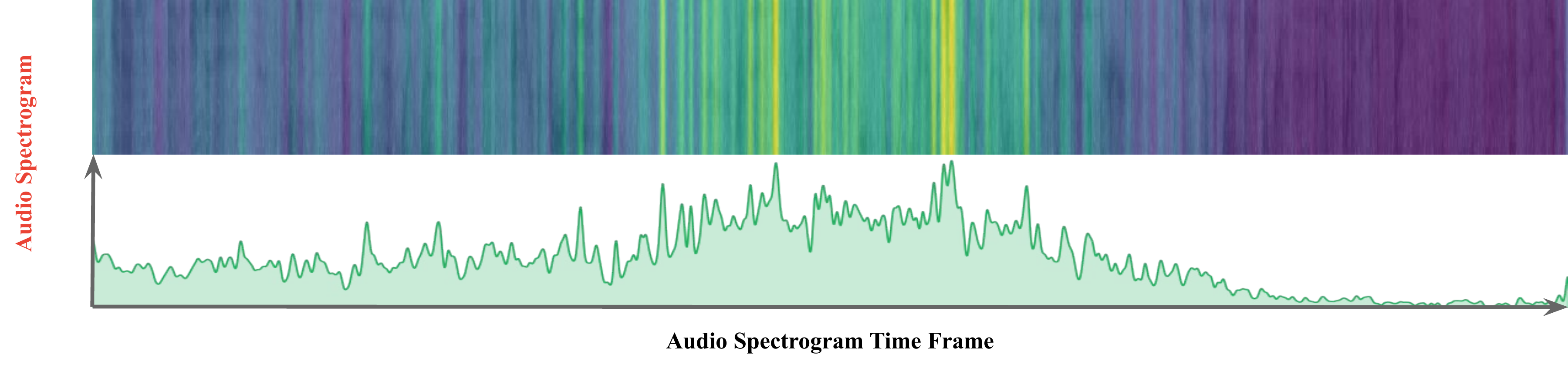}
    \includegraphics[width=0.99\textwidth]{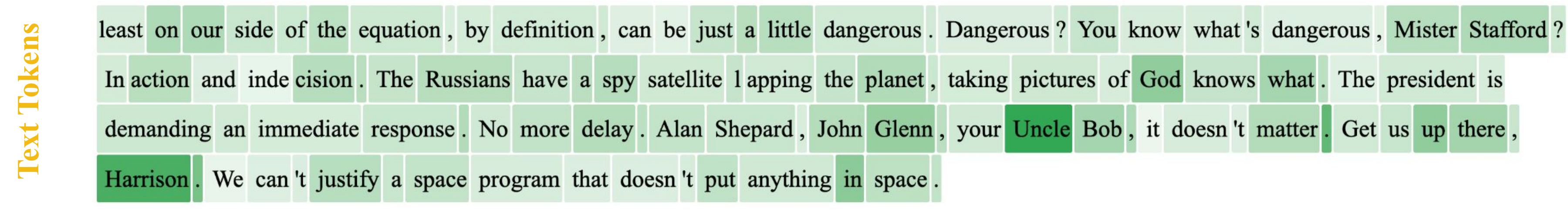}
    \caption{
    Attention maps projected into stimulus space for selected functional brain networks. Video attention was averaged over the visual network, audio attention over the default-mode network, and text attention over the limbic network, then projected onto the corresponding video frames, mel-spectrogram time frames, and transcript tokens, respectively.
    }
    \label{fig:attn_stimuli}
\end{figure*}

\paragraph{Attention Projection on Stimulus Space.} 
The alignment between attention routing maps and functional brain networks further enables a token-centric interpretation of routing behavior. For each modality, we selected the most aligned brain network and projected its routing weights back to stimulus space. The example in Figure~\ref{fig:attn_stimuli} depicts a scene from the movie \textit{Hidden Figures} in which NASA staff discuss the limitations of American suborbital missions following the Soviet orbital flight achievement. Video attention primarily focuses on the characters engaged in the discussion and shifts dynamically with the visual interaction between speakers. Audio attention closely follows the conversational content and gradually fades as the dialogue ends. In contrast, text attention emphasizes linguistically salient transcript tokens, particularly identity-related terms, names, and semantically informative words in the dialogue. While these visualizations provide qualitative insights into stimulus-level patterns, systematically evaluating their correspondence with stimulus content remains challenging due to the lack of well-defined ground-truth annotations. More rigorous validation would require large-scale analysis across diverse scenes, potentially incorporating human judgments to assess the semantic relevance of attended stimulus features, which we leave for future work.

\section{Discussion}

This work demonstrates attention–based routing as an effective and efficient computational framework for multimodal brain encoding. Unlike static feature aggregation approaches, the proposed mechanism enables parcel-specific integration of visual, auditory, and linguistic features through learnable cortical queries. The routing structure learned by the model exhibites systematic spatial organization aligned with functional brain networks. Furthermore, routing weights could be projected back into stimulus space, enabling token-centric visualization of modality-specific attention patterns across video frames, auditory streams, and transcript tokens. Together, these findings highlight the potential of attention–based routing to generate testable hypotheses about modality-specific processing and functional organization across the human cortex.

\paragraph{Limitations and Future Directions.}
Several limitations remain. First, although attention routing provides an effective computational framework for modeling multimodal brain responses, its biological plausibility  requires further investigation. Second, hardware and memory constraints limited the scale of pretrained backbone models explored in this work, leaving open the possibility that larger multimodal foundation models may yield stronger neural alignment and richer routing behavior. Third, the current framework was evaluated using fMRI recordings with relatively coarse temporal resolution; extending attention–based routing to higher-temporal-resolution modalities such as MEG, EEG, or intracranial recordings may provide further insight into dynamic cortical information flow. Finally, the interpretability of routing representations raises the possibility of stimulus optimization, where multimodal inputs could be synthesized or manipulated to maximally engage specific cortical systems and potentially facilitate the discovery of novel functional organization principles.

\clearpage
\section*{Acknowledgments}
\paragraph{Funding.} Research reported in this publication was supported in part by the National Institute of Neurological Disorders and Stroke of the National Institutes of Health under award number 4R01NS128897. The content is solely the responsibility of the authors and does not necessarily represent the official views of the National Institutes of Health.

\paragraph{Author Contributions.} P.F. led the development and implementation of the proposed framework, conducted the majority of experiments and analyses, and wrote the original manuscript in collaboration with H.A. E.H. contributed to the initial methodological exploration and set up the data pipeline to enable the training of the models. H.A. contributed to the conceptualization of the study and provided methodological guidance. R.A. and N.K. provided scientific advice and reviewed and edited the manuscript.






{\small
\bibliographystyle{unsrt}
\bibliography{references}
}

\newpage
\appendix
\section*{Appendix}
\section{Schaefer-1000 Parcellation}
\label{appendix_schaefer_1000}

\begin{figure*}[h!]
    \centering
    \begin{subfigure}{\textwidth}
        \centering
        \includegraphics[width=0.99\textwidth]{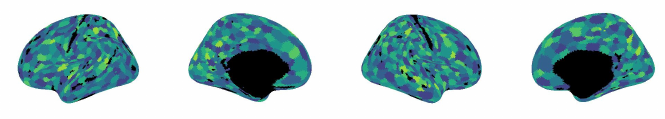}
        \caption{Schaefer-1000 Parcellation}
    \end{subfigure}
    \vspace{5pt}
    \vfill
    \begin{subfigure}{\textwidth}
        \centering
        \includegraphics[width=0.99\textwidth]{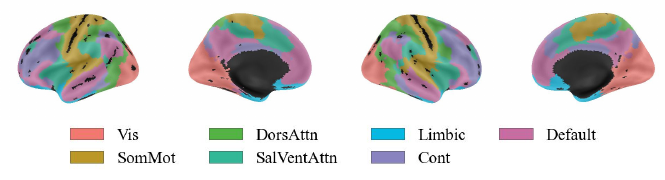}
        \caption{Yeo's 7 Functional Networks}
    \end{subfigure}
    \caption{
    Schaefer-1000 cortical parcels grouped according to the Yeo 7-network functional atlas and visualized across lateral and medial views of both hemispheres.
    }
    \label{fig:schaefer_networks}
\end{figure*}

To represent brain activity at the regional level, we adopt the Schaefer parcellation. Figure~\ref{fig:schaefer_networks} presents a cortical map of functional network organization using the Schaefer 1000-parcel atlas as well as parcels grouped into the Yeo 7-network system from Subject 1. Each panel shows a different projection of the brain (lateral, posterior, lateral, and dorsal views), showing the spatial distribution of large-scale functional systems. Distinct color-coded regions correspond to canonical networks: visual regions are concentrated in the occipital cortex, somatomotor areas along the central sulcus, attention-related networks spanning parietal and frontal regions, and default-mode areas distributed across medial prefrontal, posterior cingulate, and lateral temporal cortices. Limbic regions appear primarily in ventral and medial areas, while frontoparietal control regions occupy distributed frontal–parietal territories. 

\newpage
\section{Task Formulation}
\label{appendix_task_formulation}

\subsection{Problem Setup.}
Let
\[
\mathcal{D}
=
\left\{
(X_j^{(v)}, X_j^{(a)}, X_j^{(l)}, Y_j)
\right\}_{j=1}^{M}
\]
denote a dataset of multimodal stimulus-response pairs, where \(M\) is the number of samples. For each sample, visual, auditory, and linguistic feature sequences are represented as
\(X^{(v)} \in \mathbb{R}^{T_v \times D_v}\),
\(X^{(a)} \in \mathbb{R}^{T_a \times D_a}\), and
\(X^{(l)} \in \mathbb{R}^{T_l \times D_l}\),
where \(T_v, T_a, T_l\) denote modality-specific token lengths and \(D_v, D_a, D_l\) denote feature dimensions. Modality-specific features are projected into a shared latent space of dimension \(D_{\text{latent}}\) and concatenated into a multimodal token sequence
\[
X
=
[\tilde{X}^{(v)};\tilde{X}^{(a)};\tilde{X}^{(l)}]
\in
\mathbb{R}^{T \times D_{\text{latent}}},
\]
where \(T = T_v + T_a + T_l\). The objective is to learn a neural encoding function
\[
f_\theta : X \mapsto Y,
\]
where \(Y \in \mathbb{R}^{N}\) denotes parcel-level fMRI responses across \(N\) cortical targets.

\subsection{Attention–based Routing.}

For multihead cross-attention with $H$ heads, we define $d_h = D_{\text{latent}}/H$. For each head $h$, the query, key, and value projections are
\[
Q^{(h)} = QW_Q^{(h)}, \quad
K^{(h)} = (X+P)W_K^{(h)}, \quad
V^{(h)} = XW_V^{(h)},
\]
where
$W_Q^{(h)}, W_K^{(h)}, W_V^{(h)}
\in \mathbb{R}^{D_{\text{latent}}\times d_h}$.
The attention output of head $h$ is
\[
Z^{(h)}
=
\operatorname{softmax}
\left(
\frac{Q^{(h)}(K^{(h)})^\top}{\sqrt{d_h}}
\right)V^{(h)}.
\]
The head outputs are concatenated and projected:
\[
Z =
\operatorname{Concat}
\left(Z^{(1)},\ldots,Z^{(H)}\right)W_O,
\]
where
$W_O\in\mathbb{R}^{D_{\text{latent}}
\times D_{\text{latent}}}$.

\subsection{Linear Readout.}
For parcel-level prediction, each parcel embedding \(z_i \in \mathbb{R}^{D_{\text{latent}}}\) is mapped to its corresponding neural response through a parcel-specific linear readout:
\[
\hat{y}_i = z_i^\top w_i + b_i,
\]
where \(w_i \in \mathbb{R}^{D_{\text{latent}}}\) and \(b_i \in \mathbb{R}\). For voxel-level prediction, each voxel inherits the routed embedding of its assigned parcel and applies a voxel-specific linear projection:
\[
\hat{y}_v = z_i^\top w_v + b_v,
\]
where voxel \(v\) belongs to parcel \(i\). The model is optimized using a mean squared error objective
\[
\mathcal{L}
=
\frac{1}{M}
\sum_{j=1}^{M}
\left\|
\hat{Y}_j - Y_j
\right\|_2^2.
\]

\clearpage
\section{Ablation Study for Modality Dropout}
\label{appendix_modality_dropout_ablation}

We present an ablation study for modality dropout in model training. For each sample, modalities (video, audio, text) are independently dropped with probability $p$. To avoid degenerate cases, at least one modality is always retained by randomly selecting a modality if all are dropped. Dropped modalities are replaced with zero-valued embeddings while preserving tensor shape. The resulting modality mask is propagated to subsequent layers to ensure consistent attention masking. 

From the ablation results, encoding performance initially improves as the modality dropout probability $p$ increases, but degrades at higher values when a large fraction of training samples contains only a single modality. This trend is consistent for both parcel-level and voxel-level encoding. The optimal dropout probability lies in the range $p \in [0.3, 0.5]$. 
To balance robustness and multimodal integration, we choose to use $p = 0.3$.

\begin{table}[h!]
\centering
\small
\caption{
Ablation study of modality dropout ratio for Subject 1 using DINO / Whisper / LLaMA backbones.  Performance is reported as Pearson's $r$ on the in-distribution validation set (Friends-S6) 
and the out-of-distribution Movie10 dataset.
}
\label{tab:appendix_modality_dropout_ablation}

\begin{subtable}{\linewidth}
\centering
\caption{Parcel-level Encoding}
\begin{tabular}{c | cc | cccc}
\toprule
\textbf{Probability $\boldsymbol{p}$} & \textbf{ID (Friends-S6)} & \textbf{OOD (Movie10)}
& \textbf{Bourne} & \textbf{Figures} & \textbf{Life} & \textbf{Wolf} \\
\midrule
0.0 & 0.263 & 0.178 & 0.171 & 0.229 & 0.134 & 0.186 \\
0.1 & 0.264 & 0.180 & 0.173 & 0.237 & 0.139 & 0.187 \\
0.2 & 0.268 & 0.185 & 0.173 & \textbf{0.239} & \textbf{0.146} & 0.195 \\
0.3 & 0.268 & \textbf{0.188} & \textbf{0.178} & 0.238 & 0.143 & \textbf{0.196} \\
0.4 & 0.269 & 0.184 & 0.172 & 0.233 & 0.136 & 0.192 \\
0.5 & \textbf{0.270} & 0.187 & 0.175 & 0.235 & 0.143 & 0.194 \\
0.6 & 0.269 & 0.185 & 0.175 & 0.236 & 0.138 & 0.192 \\
0.7 & 0.268 & 0.183 & 0.177 & 0.236 & 0.135 & 0.190 \\
\bottomrule
\end{tabular}
\end{subtable}

\begin{subtable}{\linewidth}
\centering
\caption{Voxel-level Encoding}
\begin{tabular}{c | cc | cccc}
\toprule
\textbf{Probability $\boldsymbol{p}$} & \textbf{ID (Friends-S6)} & \textbf{OOD (Movie10)}
& \textbf{Bourne} & \textbf{Figures} & \textbf{Life} & \textbf{Wolf} \\
\midrule
0.0 & 0.195 & 0.129 & 0.124 & 0.176 & 0.100 & 0.131 \\
0.1 & 0.195 & 0.130 & 0.124 & 0.176 & 0.105 & 0.133 \\
0.2 & 0.196 & 0.133 & 0.123 & 0.179 & 0.106 & 0.135 \\
0.3 & \textbf{0.198} & 0.134 & 0.125 & \textbf{0.181} & 0.104 & \textbf{0.139} \\
0.4 & \textbf{0.198} & \textbf{0.136} & 0.125 & \textbf{0.181} & 0.104 & \textbf{0.139} \\
0.5 & \textbf{0.198} & 0.134 & \textbf{0.126} & 0.180 & \textbf{0.108} & 0.137 \\
0.6 & 0.196 & 0.134 & 0.125 & 0.180 & 0.107 & 0.136 \\
0.7 & 0.195 & 0.132 & 0.124 & 0.178 & 0.103 & 0.135 \\
\bottomrule
\end{tabular}
\end{subtable}
\end{table}

\newpage
\section{Ablation Study for Context Windows}
\label{appendix_context_ablations}

To investigate the influence of temporal context on brain encoding performance, we conduct ablation experiments with different stimulus window configurations. Our default setting uses a causal window of 15 preceding TRs ($\mathrm{TR}=1.49\,\mathrm{s}$), corresponding to approximately 22.4 seconds of stimulus history. This window is designed to capture temporally extended stimulus information while accounting for the delayed hemodynamic response. We compare three causal configurations using the past 5, 10, and 15 TRs (P5, P10, and P15), along with a noncausal configuration that incorporates an additional 5 future TRs (P15 F5). All experiments used the DINO/Whisper/LLaMA backbone configuration with subject-specific training.

As shown in Table~\ref{tab:appendix_temporal_window_ablation}, extending the causal context window consistently improves encoding performance across subjects and evaluation datasets. Increasing the context from 5 to 15 TRs improves the average Pearson correlation from $0.252$ to $0.272$ on Friends-S6 and from $0.147$ to $0.172$ on Movie10. In contrast, incorporating future stimulus information yields comparable performance to the default causal setting, with identical average correlations on both datasets. These results suggest that a sufficiently long causal context captures much of the temporally relevant stimulus information for the proposed architecture, while access to future stimuli provides limited additional benefit under the evaluated settings.

\begin{table}[h!]
    \centering
    \small
    \setlength{\tabcolsep}{5pt}
    \caption{\textbf{Temporal context window ablation.}}
    \label{tab:appendix_temporal_window_ablation}
    \begin{tabular}{ccccccccc}
        \toprule
        & \multicolumn{2}{c}{\textbf{P5}}
        & \multicolumn{2}{c}{\textbf{P10}}
        & \multicolumn{2}{c}{\textbf{P15}}
        & \multicolumn{2}{c}{\textbf{P15 F5}} \\
        \cmidrule(lr){2-3}
        \cmidrule(lr){4-5}
        \cmidrule(lr){6-7}
        \cmidrule(lr){8-9}
        \textbf{Subject}
        & \textbf{S6} & \textbf{M10}
        & \textbf{S6} & \textbf{M10}
        & \textbf{S6} & \textbf{M10}
        & \textbf{S6} & \textbf{M10} \\
        \midrule
        1 & 0.242 & 0.156 & 0.258 & 0.173 & 0.268 & 0.181 & 0.267 & 0.186 \\
        2 & 0.253 & 0.148 & 0.265 & 0.160 & 0.272 & 0.168 & 0.271 & 0.167 \\
        3 & 0.276 & 0.159 & 0.289 & 0.178 & 0.294 & 0.185 & 0.293 & 0.178 \\
        5 & 0.236 & 0.125 & 0.247 & 0.147 & 0.255 & 0.154 & 0.255 & 0.157 \\
        \midrule
        Avg. & 0.252 & 0.147 & 0.265 & 0.165
        & \textbf{0.272} & \textbf{0.172}
        & \textbf{0.272} & \textbf{0.172} \\
        \bottomrule
    \end{tabular}
\end{table}

\newpage
\section{Number of Trainable Parameters}
\label{appendix_model_size}

\begin{table}[h!]
\centering
\small
\caption{
\textbf{Number of trainable parameters across models.}
}
\label{tab:appendix_model_size}

\begin{subtable}{\linewidth}
\centering
\caption{DINO / Whisper / LLaMA}
\begin{tabular}{c | c | c | c | c}
\toprule
\textbf{Group} & \textbf{Subject} & \textbf{Trainable Num Param} & \textbf{Total Num Param} 
& \textbf{Ratio}  \\
\midrule

\multirow{4}{*}{Parcel}
& 1 & 9.95M & 1.57B & 0.63\% \\
& 2 & 9.95M & 1.57B & 0.63\% \\
& 3 & 9.95M & 1.57B & 0.63\% \\
& 5 & 9.95M & 1.57B & 0.63\% \\

\midrule

\multirow{4}{*}{Voxel}
& 1 & 103.55M & 1.67B & 6.21\% \\
& 2 & 100.91M & 1.66B & 6.06\% \\
& 3 & 103.80M & 1.67B & 6.23\% \\
& 5 & 103.75M & 1.67B & 6.22\% \\

\bottomrule
\end{tabular}
\end{subtable}

\vspace{6pt}

\begin{subtable}{\linewidth}
\centering
\caption{VideoMAE / Wav2Vec / DeBERTa}
\begin{tabular}{c | c | c | c | c}
\toprule
\textbf{Group} & \textbf{Subject} & \textbf{Trainable Num Param} & \textbf{Total Num Param} 
& \textbf{Ratio} \\
\midrule

\multirow{4}{*}{Parcel}
& 1 & 9.19M & 0.86B & 1.07\% \\
& 2 & 9.19M & 0.86B & 1.07\% \\
& 3 & 9.19M & 0.86B & 1.07\% \\
& 5 & 9.19M & 0.86B & 1.07\% \\

\midrule

\multirow{4}{*}{Voxel}
& 1 & 102.79M & 0.95B & 10.78\% \\
& 2 & 100.14M & 0.95B & 10.53\% \\
& 3 & 103.03M & 0.95B & 10.80\% \\
& 5 & 102.99M & 0.95B & 10.80\% \\

\bottomrule
\end{tabular}
\end{subtable}

\end{table}

\newpage
\section{Modality Selectivity in Attention}
\label{appendix_modality_selectivity}

\subsection{Formulation}
\label{appendix_modality_selectivity_formulation}
To characterize modality preferences across cortical parcels, we derive parcel-wise routing distributions from the learned cross-attention weights. For each stimulus sample $s$, attention
weights are first averaged across attention heads. For parcel $i$ and modality $m$, we then compute the mean attention weight over modality-specific tokens:
\[
q_{i,m}^{(s)}
=
\frac{1}{|\mathcal{T}_m^{(s)}|}
\sum_{t \in \mathcal{T}_m^{(s)}} A_{i,t}^{(s)},
\]
where $\mathcal{T}_m^{(s)}$ denotes the set of valid tokens belonging to modality $m$, and $A_{i,t}^{(s)}$ denotes the head-averaged attention weight assigned by parcel $i$ to token
$t$. To account for differences in token counts across modalities, these scores are normalized across modalities:
\[
p_{i,m}^{(s)}
=
\frac{q_{i,m}^{(s)}}
{\sum_{m'}q_{i,m'}^{(s)}}.
\]
We then average the normalized distributions across stimulus samples to obtain the parcel-specific modality routing preferences $p_{i,m}$. Modality selectivity is quantified as one minus the normalized entropy of the average routing distribution:
\[
S_i
=
1+
\frac{\sum_{m=1}^{M}p_{i,m}\log p_{i,m}}{\log M},
\]
where $M=3$ denotes the number of modalities. Under this formulation, $S_i=1$ indicates an exclusive average routing preference for a single modality, whereas $S_i=0$ corresponds
to a uniform average routing distribution across modalities. Thus, higher selectivity values indicate more concentrated modality preferences across the evaluated stimuli.

\newpage
\subsection{Modality Selectivity Visualization}
\label{appendix_modality_selectivity_vis}
\begin{figure*}[h!]
    \centering
    \begin{subfigure}{0.63\textwidth}
        \centering
        \includegraphics[width=\linewidth]{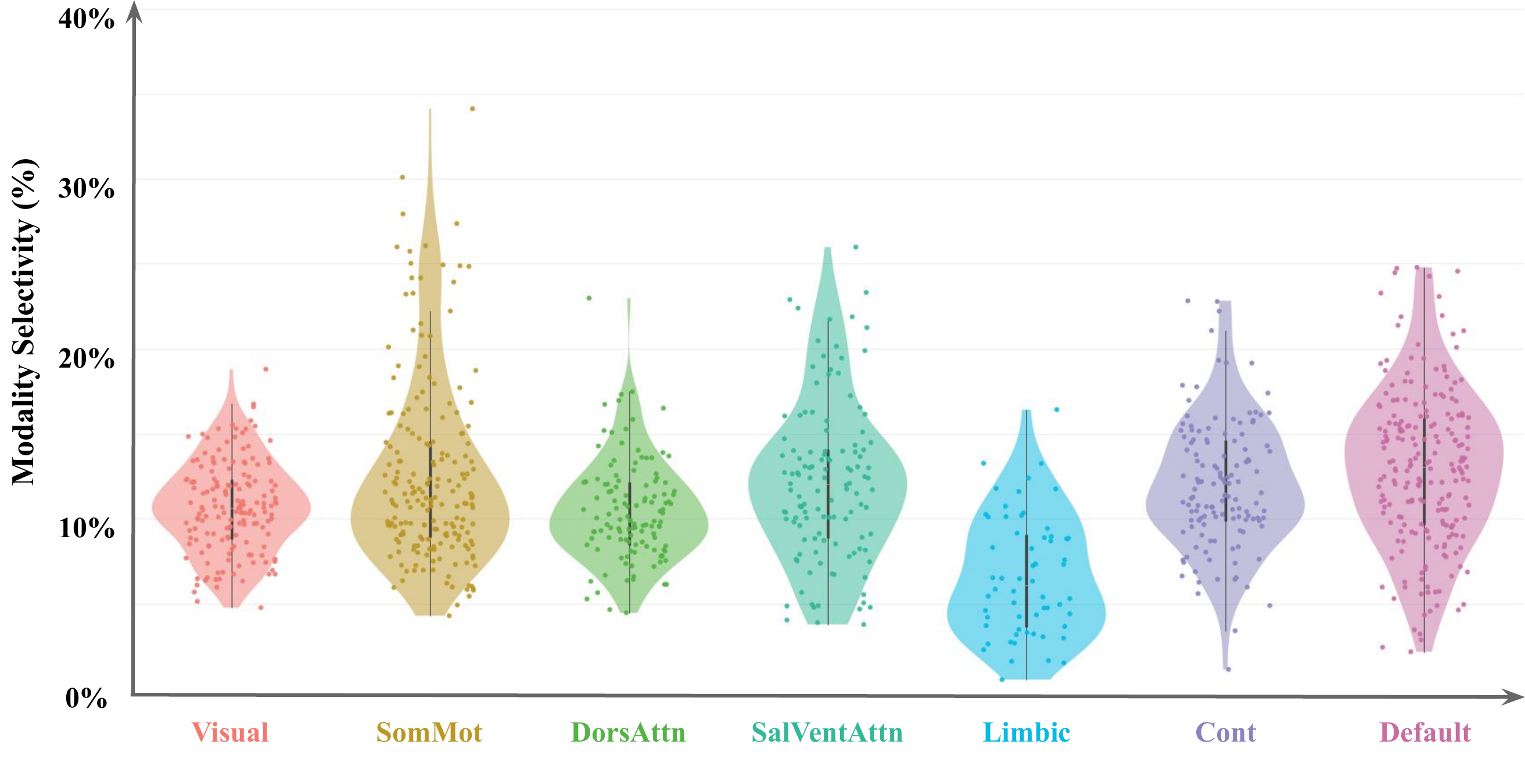}
        \caption{Network-wise Modality Selectivity}
        \label{fig:modality_selectivity_dwl_dist}
    \end{subfigure}
    \hfill
    \begin{subfigure}{0.36\textwidth}
        \centering
        \includegraphics[width=\linewidth]{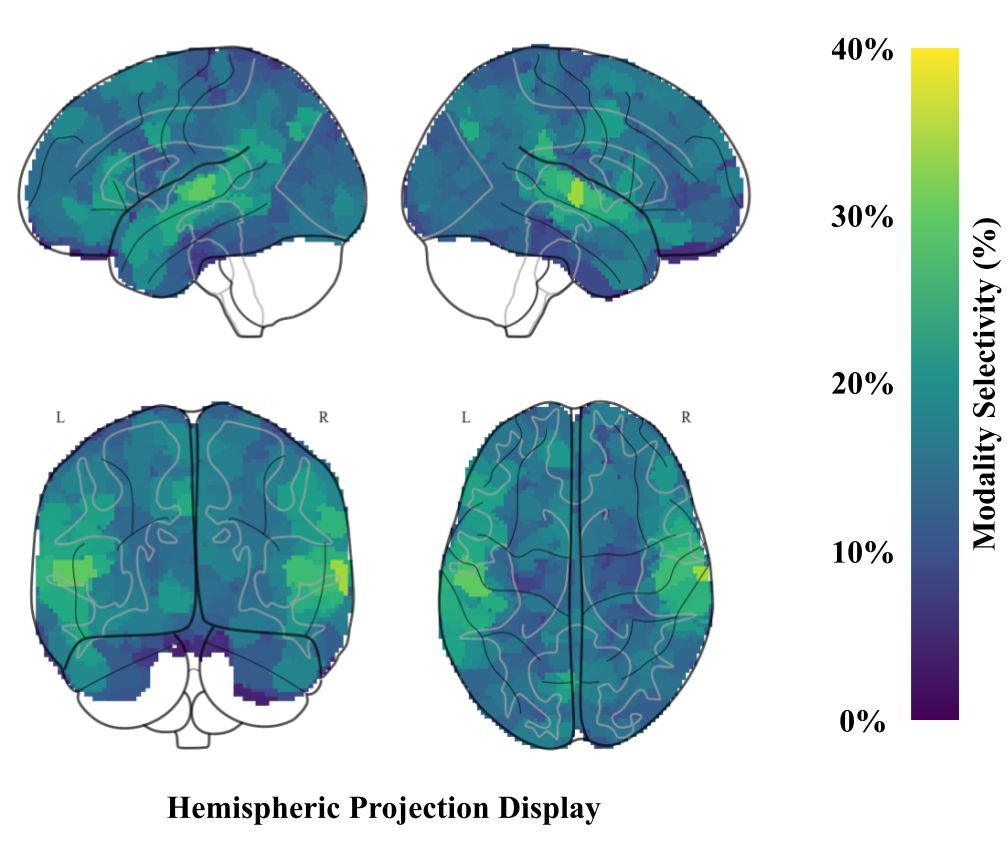}
        \caption{Modality Selectivity Atlas}
        \label{fig:modality_selectivity_dwl_brain}
    \end{subfigure}
    \caption{
    Modality selectivity of parcels on the test set of Subject 1, computed using the DINO, Whisper, and LLaMA backbones.
    }
    \label{fig:appendix_modality_selectivity_dwl}
\end{figure*}

\begin{figure*}[h!]
    \centering
    \begin{subfigure}{0.63\textwidth}
        \centering
        \includegraphics[width=\linewidth]{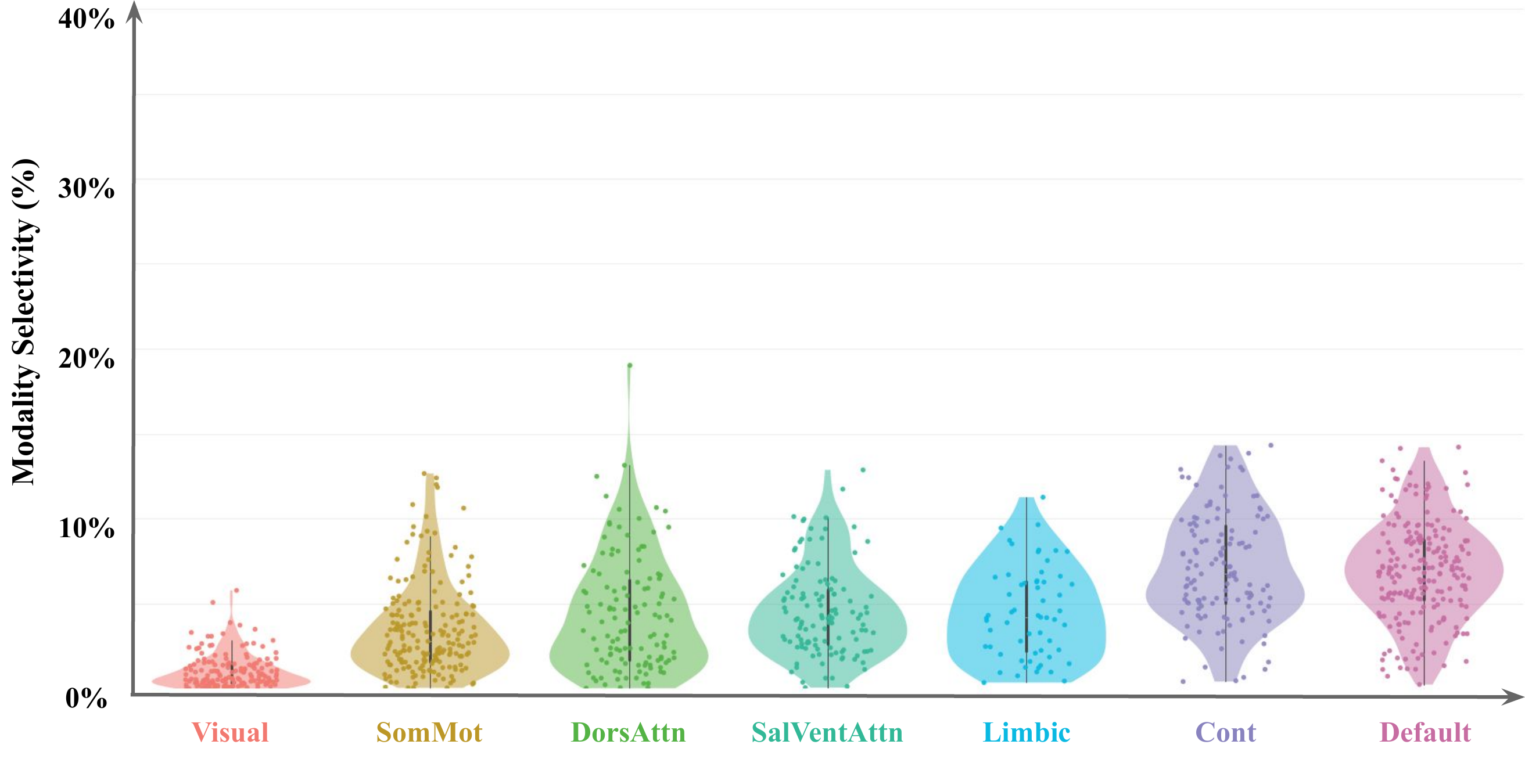}
        \caption{Network-wise Modality Selectivity}
        \label{fig:modality_selectivity_vwd_dist}
    \end{subfigure}
    \hfill
    \begin{subfigure}{0.36\textwidth}
        \centering
        \includegraphics[width=\linewidth]{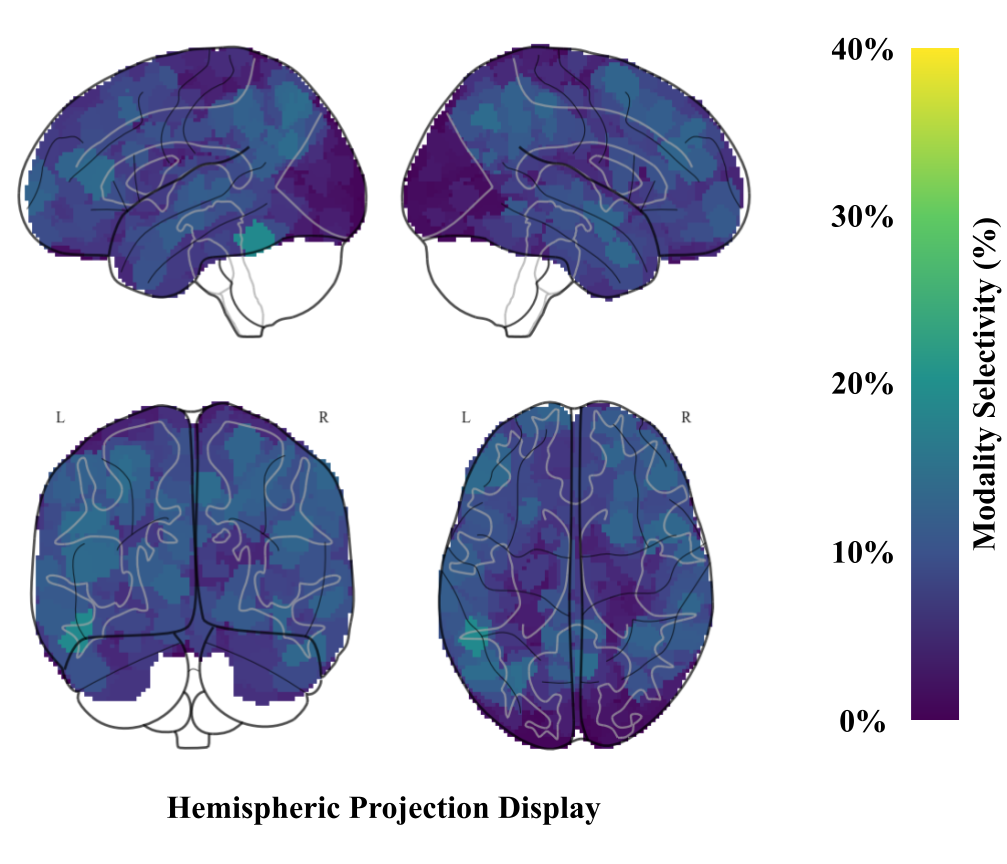}
        \caption{Modality Selectivity Atlas}
        \label{fig:modality_selectivity_vwd_brain}
    \end{subfigure}
    \caption{
    Modality selectivity of parcels on the test set of Subject 1, computed using the VideoMAE, Wav2Vec, and DeBERTa backbones.
    }
    \label{fig:appendix_modality_selectivity_vwd}
\end{figure*}

Figures~\ref{fig:appendix_modality_selectivity_dwl} and~\ref{fig:appendix_modality_selectivity_vwd} visualize parcel-wise modality selectivity for the two backbone configurations. The left panels show network-wise selectivity distributions aggregated according to the Yeo 7 functional networks, while the right panels project selectivity values onto the cortical surface atlas.  Although backbone choice may influence modality selectivity due to differences in training objectives, datasets, and inductive biases, the two configurations exhibit an average difference of approximately 8\% in the proportions of parcels preferentially attending to each modality. 

\newpage
\section{Brain Encoding Performance}
\subsection{Parcel-level Encoding}
\label{appendix_parcel_eval_per_subject}

\begin{table}[h!]
\centering
\small
\caption{
\textbf{Parcel-level brain encoding performance (Pearson's $\boldsymbol{r}$)} for two backbone combinations. The models are evaluated on the in-distribution validation set (Friends-S6) 
and on the out-of-distribution Movie10 dataset, which comprises four movies 
(Bourne, Figures, Life, and Wolf).
}
\label{tab:appendix_parcel_eval_per_subject}

\begin{subtable}{\linewidth}
\centering
\caption{DINO / Whisper / LLaMA}
\begin{tabular}{c | c | cc | cccc}
\toprule
\textbf{Backbone} & \textbf{Subject} & \textbf{ID (Friends-S6)} & \textbf{OOD (Movie10)} 
& \textbf{Bourne} & \textbf{Figures} & \textbf{Life} & \textbf{Wolf} \\
\midrule
\multirow{4}{*}{Multimodal}
& 1 & 0.268 & 0.181 & 0.175 & 0.238 & 0.136 & 0.192 \\
& 2 & 0.272 & 0.168 & 0.141 & 0.226 & 0.140 & 0.183 \\
& 3 & 0.294 & 0.185 & 0.182 & 0.227 & 0.160 & 0.193 \\
& 5 & 0.255 & 0.154 & 0.140 & 0.197 & 0.121 & 0.170 \\
\midrule
\multirow{4}{*}{Video-only}
& 1 & 0.196 & 0.105 & 0.122 & 0.152 & 0.061 & 0.105 \\
& 2 & 0.196 & 0.095 & 0.097 & 0.135 & 0.060 & 0.101 \\
& 3 & 0.225 & 0.113 & 0.122 & 0.146 & 0.077 & 0.116 \\
& 5 & 0.194 & 0.089 & 0.097 & 0.112 & 0.051 & 0.097 \\
\midrule
\multirow{4}{*}{Audio-only}
& 1 & 0.244 & 0.170 & 0.146 & 0.219 & 0.150 & 0.170 \\
& 2 & 0.249 & 0.158 & 0.120 & 0.213 & 0.153 & 0.163 \\
& 3 & 0.263 & 0.169 & 0.149 & 0.212 & 0.166 & 0.169 \\
& 5 & 0.234 & 0.150 & 0.121 & 0.190 & 0.140 & 0.157 \\
\midrule
\multirow{4}{*}{Text-only}
& 1 & 0.138 & 0.085 & 0.046 & 0.066 & 0.042 & 0.088 \\
& 2 & 0.154 & 0.090 & 0.065 & 0.130 & 0.078 & 0.114 \\
& 3 & 0.140 & 0.072 & 0.072 & 0.096 & 0.058 & 0.092 \\
& 5 & 0.132 & 0.067 & 0.059 & 0.096 & 0.039 & 0.085 \\
\bottomrule
\end{tabular}
\end{subtable}

\begin{subtable}{\linewidth}
\centering
\caption{VideoMAE / Wav2Vec / DeBERTa}
\begin{tabular}{c | c | cc | cccc}
\toprule
\textbf{Backbone} & \textbf{Subject} & \textbf{ID (Friends-S6)} & \textbf{OOD (Movie10)} 
& \textbf{Bourne} & \textbf{Figures} & \textbf{Life} & \textbf{Wolf} \\
\midrule
\multirow{4}{*}{Multimodal}
& 1 & 0.246 & 0.161 & 0.138 & 0.215 & 0.135 & 0.162 \\
& 2 & 0.248 & 0.147 & 0.112 & 0.198 & 0.138 & 0.153 \\
& 3 & 0.267 & 0.160 & 0.144 & 0.199 & 0.149 & 0.165 \\
& 5 & 0.231 & 0.124 & 0.105 & 0.158 & 0.106 & 0.135 \\
\midrule
\multirow{4}{*}{Video-only}
& 1 & 0.164 & 0.091 & 0.089 & 0.124 & 0.061 & 0.090 \\
& 2 & 0.162 & 0.079 & 0.062 & 0.114 & 0.056 & 0.085 \\
& 3 & 0.186 & 0.092 & 0.084 & 0.123 & 0.066 & 0.094 \\
& 5 & 0.163 & 0.069 & 0.061 & 0.090 & 0.054 & 0.074 \\
\midrule
\multirow{4}{*}{Audio-only}
& 1 & 0.219 & 0.130 & 0.109 & 0.172 & 0.115 & 0.130 \\
& 2 & 0.218 & 0.114 & 0.089 & 0.157 & 0.114 & 0.117 \\
& 3 & 0.239 & 0.130 & 0.116 & 0.162 & 0.116 & 0.133 \\
& 5 & 0.211 & 0.107 & 0.089 & 0.130 & 0.092 & 0.116 \\
\midrule
\multirow{4}{*}{Text-only}
& 1 & 0.127 & 0.073 & 0.037 & 0.096 & 0.055 & 0.072 \\
& 2 & 0.144 & 0.076 & 0.028 & 0.103 & 0.058 & 0.076 \\
& 3 & 0.126 & 0.063 & 0.033 & 0.079 & 0.057 & 0.059 \\
& 5 & 0.122 & 0.056 & 0.022 & 0.072 & 0.030 & 0.059 \\
\bottomrule
\end{tabular}
\end{subtable}
\end{table}

\newpage
\subsection{Voxel-level Encoding}
\label{appendix_voxel_eval_per_subject}
\begin{table}[h!]
\centering
\small
\caption{
\textbf{Voxel-level brain encoding performance (Pearson's $\boldsymbol{r}$)} for two backbone combinations. The models are evaluated on the in-distribution validation set (Friends-S6) 
and on the out-of-distribution Movie10 dataset, which comprises four movies 
(Bourne, Figures, Life, and Wolf).
}
\label{tab:appendix_voxel_eval_per_subject}

\begin{subtable}{\linewidth}
\centering
\caption{DINO / Whisper / LLaMA}
\begin{tabular}{c | c | cc | cccc}
\toprule
\textbf{Backbone} & \textbf{Subject} & \textbf{ID (Friends-S6)} & \textbf{OOD (Movie10)} 
& \textbf{Bourne} & \textbf{Figures} & \textbf{Life} & \textbf{Wolf} \\
\midrule
\multirow{4}{*}{Multimodal}
& 1 & 0.198 & 0.133 & 0.127 & 0.183 & 0.105 & 0.137 \\
& 2 & 0.198 & 0.124 & 0.101 & 0.170 & 0.111 & 0.130 \\
& 3 & 0.227 & 0.145 & 0.141 & 0.185 & 0.130 & 0.150 \\
& 5 & 0.190 & 0.114 & 0.100 & 0.153 & 0.100 & 0.120 \\
\midrule
\multirow{4}{*}{Video-only}
& 1 & 0.145 & 0.077 & 0.091 & 0.118 & 0.053 & 0.077 \\
& 2 & 0.140 & 0.065 & 0.065 & 0.100 & 0.048 & 0.068 \\
& 3 & 0.176 & 0.087 & 0.097 & 0.121 & 0.051 & 0.092 \\
& 5 & 0.147 & 0.062 & 0.067 & 0.088 & 0.045 & 0.069 \\
\midrule
\multirow{4}{*}{Audio-only}
& 1 & 0.180 & 0.125 & 0.106 & 0.167 & 0.115 & 0.121 \\
& 2 & 0.180 & 0.113 & 0.083 & 0.158 & 0.111 & 0.114 \\
& 3 & 0.204 & 0.134 & 0.113 & 0.172 & 0.131 & 0.133 \\
& 5 & 0.177 & 0.109 & 0.088 & 0.142 & 0.103 & 0.110 \\
\midrule
\multirow{4}{*}{Text-only}
& 1 & 0.103 & 0.063 & 0.032 & 0.061 & 0.039 & 0.069 \\
& 2 & 0.114 & 0.060 & 0.051 & 0.099 & 0.067 & 0.080 \\
& 3 & 0.110 & 0.057 & 0.037 & 0.066 & 0.040 & 0.068 \\
& 5 & 0.098 & 0.050 & 0.035 & 0.065 & 0.023 & 0.061 \\
\bottomrule
\end{tabular}
\end{subtable}

\begin{subtable}{\linewidth}
\centering
\caption{VideoMAE / Wav2Vec / DeBERTa}
\begin{tabular}{c | c | cc | cccc}
\toprule
\textbf{Backbone} & \textbf{Subject} & \textbf{ID (Friends-S6)} & \textbf{OOD (Movie10)} 
& \textbf{Bourne} & \textbf{Figures} & \textbf{Life} & \textbf{Wolf} \\
\midrule
\multirow{4}{*}{Multimodal}
& 1 & 0.182 & 0.119 & 0.093 & 0.157 & 0.101 & 0.112 \\
& 2 & 0.181 & 0.107 & 0.074 & 0.144 & 0.098 & 0.101 \\
& 3 & 0.208 & 0.129 & 0.111 & 0.160 & 0.119 & 0.124 \\
& 5 & 0.177 & 0.094 & 0.071 & 0.121 & 0.080 & 0.095 \\
\midrule
\multirow{4}{*}{Video-only}
& 1 & 0.123 & 0.065 & 0.065 & 0.091 & 0.044 & 0.062 \\
& 2 & 0.119 & 0.057 & 0.044 & 0.087 & 0.043 & 0.060 \\
& 3 & 0.146 & 0.072 & 0.070 & 0.097 & 0.053 & 0.073 \\
& 5 & 0.124 & 0.052 & 0.048 & 0.074 & 0.045 & 0.053 \\
\midrule
\multirow{4}{*}{Audio-only}
& 1 & 0.165 & 0.098 & 0.080 & 0.136 & 0.091 & 0.094 \\
& 2 & 0.159 & 0.090 & 0.068 & 0.126 & 0.093 & 0.089 \\
& 3 & 0.187 & 0.105 & 0.095 & 0.135 & 0.096 & 0.105 \\
& 5 & 0.163 & 0.079 & 0.062 & 0.104 & 0.070 & 0.083 \\
\midrule
\multirow{4}{*}{Text-only}
& 1 & 0.121 & 0.088 & 0.072 & 0.122 & 0.075 & 0.085 \\
& 2 & 0.134 & 0.087 & 0.061 & 0.124 & 0.087 & 0.087 \\
& 3 & 0.138 & 0.091 & 0.079 & 0.123 & 0.077 & 0.088 \\
& 5 & 0.121 & 0.078 & 0.064 & 0.108 & 0.066 & 0.076 \\
\bottomrule
\end{tabular}
\end{subtable}

\end{table}

\newpage
\section{Cross-subject training and baseline comparisons}
\label{appendix_cross_subj_baselines}

\begin{figure*}[h!]
    \centering
    \includegraphics[width=1\textwidth]{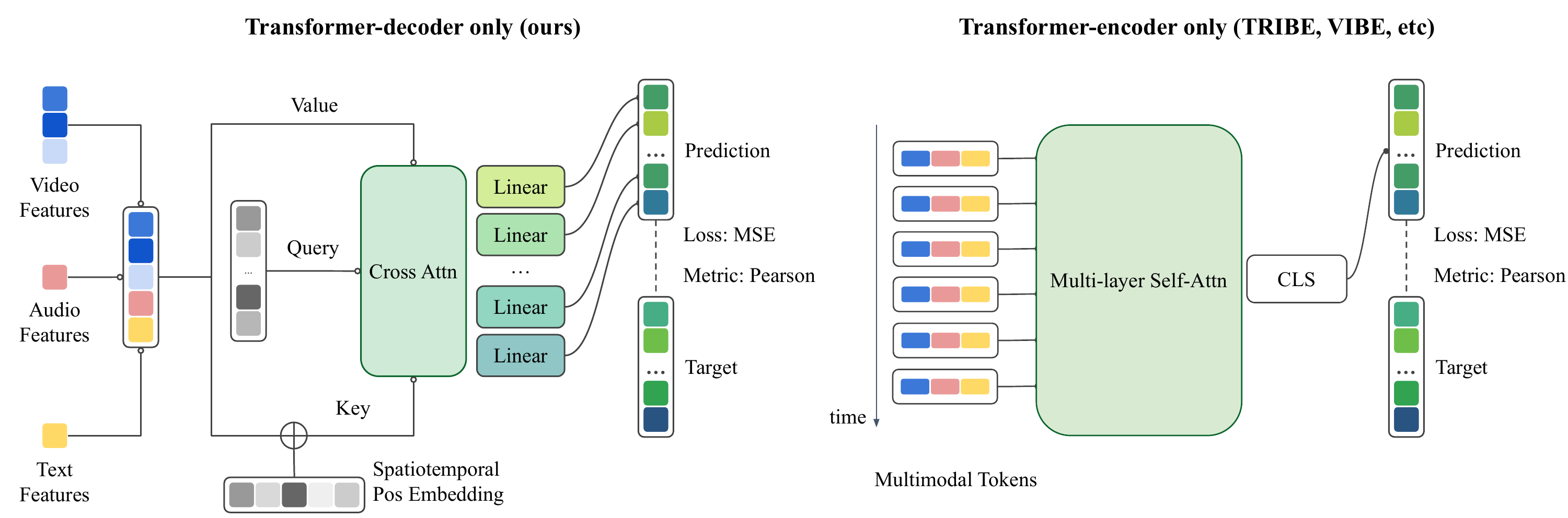}
    \caption{
    Architectural comparison of MM-BEAR and the Transformer-encoder baseline.
    }
    \label{fig:appendix_model_baseline}
\end{figure*}

To further evaluate the effectiveness of the proposed attention routing architecture, we investigated cross-subject training and compared our model against alternative multimodal fusion approaches. Figure ~\ref{fig:appendix_model_baseline} illustrates the architectural differences between \textbf{MM-BEAR} with approaches from prior literature. 

To assess the effectiveness of parcel-specific attention routing relative to alternative multimodal fusion strategies, we implemented two additional baselines under the same training and evaluation settings. The first is a \textbf{Transformer-encoder baseline}, following an architectural approach explored in prior brain encoding work. Specifically, multimodal features are extracted over a 16-TR temporal window and temporally pooled within each TR bin. Features from each modality are projected to 256 dimensions and concatenated to form 16 multimodal tokens of dimension 768. These tokens are processed by an 8-layer Transformer encoder with a learnable CLS token, whose output is used to predict responses across 1,000 cortical parcels. The second is a \textbf{Concatenation--MLP baseline}, which concatenates aggregated multimodal features from modality-specific backbones (same as the first baseline) and maps the resulting representation to fMRI responses through a learned readout.

Rather than directly comparing against published leaderboard scores, which were obtained using different data splits and modeling choices, we implement these baseline architectures within our evaluation framework. This is important because existing approaches may incorporate additional design choices, such as noncausal temporal windows, denser temporal sampling, multi-layer feature aggregation, larger pretrained backbones, and model ensembles. Our controlled comparisons therefore provide a more consistent basis for evaluating alternative fusion architectures. Under the same experimental protocol, \textbf{MM-BEAR} achieves higher parcel-level encoding accuracy than both the concatenation--MLP and Transformer-encoder baselines while requiring fewer trainable parameters (Table~\ref{tab:appendix_fusion_parameters}). These results support parcel-specific attention routing as a parameter-efficient alternative to conventional multimodal fusion architectures.

\begin{table}[h]
    \centering
    \small
    \caption{\textbf{Parameter comparison of multimodal fusion architectures.}}
    \label{tab:appendix_fusion_parameters}

    \begin{tabular}{cccc}
        \toprule
        \textbf{Model}
        & \textbf{Trainable Param.}
        & \textbf{Total Param.}
        & \textbf{Ratio} \\
        \midrule
        MM-BEAR                  & 11 M & 1.58 B & 0.70\% \\
        Transformer-Encoder Fusion & 35 M & 1.60 B & 2.20\% \\
        Concatenation-then-MLP  & 12 M & 1.57 B & 0.76\% \\
        \bottomrule
    \end{tabular}
\end{table}

\newpage
\section{Causal Intervention}
\label{appendix_causal_intervention}

\subsection{Influence on Parcel-level Encoding Performance}
\label{appendix_parcel_causal_intervention}

\begin{table}[h!]
\centering
\small
\caption{
\textbf{Causal effect of modality removal on parcel-level encoding performance (Pearson’s $\boldsymbol{r}$).} 
Each value reports the change in performance relative to the multimodal baseline after removing a single modality (video, audio, or text). More negative values indicate larger performance degradation. Bold values denote the largest performance drop within each subject.
}
\label{tab:appendix_parcel_causal_intervention}

\begin{subtable}{\linewidth}
\centering
\caption{DINO / Whisper / LLaMA}
\begin{tabular}{c | c | c | cccc}
\toprule
\textbf{Subject} & \textbf{Modality Removal} & \textbf{OOD (Movie10)} 
& \textbf{Bourne} & \textbf{Figures} & \textbf{Life} & \textbf{Wolf} \\
\midrule

\multirow{3}{*}{1}
& Video & \underline{-0.011} & \underline{-0.031} & \underline{-0.021} & 0.011 & \underline{-0.020} \\
& Audio & \textbf{-0.060} & \textbf{-0.051} & \textbf{-0.072} & \textbf{-0.078} & \textbf{-0.055} \\
& Text  & -0.003 & -0.001 & -0.003 & 0.000 & -0.005 \\

\midrule

\multirow{3}{*}{2}
& Video & \underline{-0.007} & \underline{-0.022} & \underline{-0.011} & 0.015 & \underline{-0.017} \\
& Audio & \textbf{-0.058} & \textbf{-0.039} & \textbf{-0.075} & \textbf{-0.076} & \textbf{-0.054} \\
& Text  & -0.004 & -0.001 & -0.004 & \underline{-0.001} & -0.006 \\

\midrule

\multirow{3}{*}{3}
& Video & \underline{-0.019} & \underline{-0.038} & \underline{-0.020} & \underline{-0.002} & \underline{-0.026} \\
& Audio & \textbf{-0.069} & \textbf{-0.055} & \textbf{-0.084} & \textbf{-0.087} & \textbf{-0.065} \\
& Text  & -0.001 & -0.001 & -0.001 & 0.000 & -0.002 \\

\midrule

\multirow{3}{*}{5}
& Video & \underline{-0.006} & \underline{-0.020} & \underline{-0.009} & 0.019 & \underline{-0.014} \\
& Audio & \textbf{-0.060} & \textbf{-0.042} & \textbf{-0.072} & \textbf{-0.075} & \textbf{-0.056} \\
& Text  & -0.001 & -0.001 & -0.002 & 0.001 & -0.002 \\

\bottomrule
\end{tabular}
\end{subtable}

\begin{subtable}{\linewidth}
\centering
\caption{VideoMAE / Wav2Vec / DeBERTa}
\begin{tabular}{c | c | c | cccc}
\toprule
\textbf{Subject} & \textbf{Modality Removal} & \textbf{OOD (Movie10)} 
& \textbf{Bourne} & \textbf{Figures} & \textbf{Life} & \textbf{Wolf} \\
\midrule

\multirow{3}{*}{1}
& Video & -0.021 & \textbf{-0.026} & \underline{-0.026} & \underline{-0.015} & \underline{-0.022} \\
& Audio & \textbf{-0.036} & \underline{-0.025} & \textbf{-0.041} & \textbf{-0.050} & \textbf{-0.035} \\
& Text  & \underline{-0.021} & -0.015 & -0.029 & -0.010 & -0.020 \\

\midrule

\multirow{3}{*}{2}
& Video & -0.016 & \underline{-0.015} & -0.021 & -0.015 & -0.019 \\
& Audio & \textbf{-0.027} & \textbf{-0.019} & \underline{-0.029} & \textbf{-0.040} & \textbf{-0.026} \\
& Text  & \underline{-0.023} & -0.013 & \textbf{-0.031} & \underline{-0.015} & \underline{-0.023} \\

\midrule

\multirow{3}{*}{3}
& Video & \underline{-0.024} & \underline{-0.026} & \underline{-0.032} & \underline{-0.020} & \underline{-0.027} \\
& Audio & \textbf{-0.039} & \textbf{-0.037} & \textbf{-0.037} & \textbf{-0.060} & \textbf{-0.038} \\
& Text  & -0.015 & -0.009 & -0.017 & -0.009 & -0.016 \\

\midrule

\multirow{3}{*}{5}
& Video & -0.013 & \underline{-0.014} & -0.018 & \underline{-0.019} & -0.014 \\
& Audio & \textbf{-0.026} & \textbf{-0.016} & \textbf{-0.026} & \textbf{-0.035} & \textbf{-0.031} \\
& Text  & \underline{-0.017} & -0.011 & \underline{-0.023} & -0.010 & \underline{-0.017} \\

\bottomrule
\end{tabular}
\end{subtable}

\end{table}

\newpage
\subsection{Influence on Voxel-level Encoding Performance}
\label{appendix_voxel_causal_intervention}

\begin{table}[h!]
\centering
\small
\caption{
\textbf{Causal effect of modality removal on voxel-level encoding performance (Pearson’s $\boldsymbol{r}$).} 
Each value reports the change in performance relative to the multimodal baseline after removing a single modality (video, audio, or text). More negative values indicate larger performance degradation. Bold values denote the largest performance drop within each subject.
}
\label{tab:appendix_voxel_causal_intervention}

\begin{subtable}{\linewidth}
\centering
\caption{DINO / Whisper / LLaMA}
\begin{tabular}{c | c | c | cccc}
\toprule
\textbf{Subject} & \textbf{Modality Removal} & \textbf{OOD (Movie10)} 
& \textbf{Bourne} & \textbf{Figures} & \textbf{Life} & \textbf{Wolf} \\
\midrule

\multirow{3}{*}{1}
& Video & \underline{-0.010} & \underline{-0.024} & \underline{-0.020} & 0.003 & \underline{-0.015} \\
& Audio & \textbf{-0.044} & \textbf{-0.038} & \textbf{-0.053} & \textbf{-0.057} & \textbf{-0.037} \\
& Text  & -0.002 & 0.000 & -0.002 & \underline{0.000} & -0.004 \\

\midrule

\multirow{3}{*}{2}
& Video & \underline{-0.008} & \underline{-0.015} & \underline{-0.012} & 0.003 & \underline{-0.012} \\
& Audio & \textbf{-0.040} & \textbf{-0.028} & \textbf{-0.051} & \textbf{-0.060} & \textbf{-0.036} \\
& Text  & -0.003 & -0.001 & -0.004 & \underline{-0.001} & -0.004 \\

\midrule

\multirow{3}{*}{3}
& Video & \underline{-0.014} & \underline{-0.028} & \underline{-0.017} & \underline{-0.002} & \underline{-0.021} \\
& Audio & \textbf{-0.049} & \textbf{-0.036} & \textbf{-0.060} & \textbf{-0.067} & \textbf{-0.046} \\
& Text  & -0.001 & -0.001 & -0.001 & 0.000 & -0.001 \\

\midrule

\multirow{3}{*}{5}
& Video & \underline{-0.009} & \underline{-0.016} & \underline{-0.012} & 0.000 & \underline{-0.013} \\
& Audio & \textbf{-0.050} & \textbf{-0.034} & \textbf{-0.061} & \textbf{-0.054} & \textbf{-0.049} \\
& Text  & 0.000 & 0.000 & -0.001 & \underline{0.000} & -0.001 \\

\bottomrule
\end{tabular}
\end{subtable}

\begin{subtable}{\linewidth}
\centering
\caption{VideoMAE / Wav2Vec / DeBERTa}
\begin{tabular}{c | c | c | cccc}
\toprule
\textbf{Subject} & \textbf{Modality Removal} & \textbf{OOD (Movie10)} 
& \textbf{Bourne} & \textbf{Figures} & \textbf{Life} & \textbf{Wolf} \\
\midrule

\multirow{3}{*}{1}
& Video & -0.010 & \textbf{-0.013} & -0.012 & \underline{-0.011} & -0.012 \\
& Audio & \textbf{-0.017} & \underline{-0.006} & \textbf{-0.019} & \textbf{-0.028} & \textbf{-0.019} \\
& Text  & \underline{-0.011} & -0.004 & \underline{-0.016} & -0.005 & \underline{-0.012} \\

\midrule

\multirow{3}{*}{2}
& Video & -0.004 & \underline{-0.004} & -0.009 & -0.005 & -0.004 \\
& Audio & \textbf{-0.011} & \textbf{-0.007} & \underline{-0.012} & \textbf{-0.020} & \underline{-0.010} \\
& Text  & \underline{-0.011} & -0.004 & \textbf{-0.014} & \underline{-0.012} & \textbf{-0.011} \\

\midrule

\multirow{3}{*}{3}
& Video & \underline{-0.014} & \underline{-0.017} & \underline{-0.019} & \underline{-0.013} & \underline{-0.014} \\
& Audio & \textbf{-0.025} & \textbf{-0.023} & \textbf{-0.023} & \textbf{-0.042} & \textbf{-0.023} \\
& Text  & -0.006 & -0.002 & -0.008 & -0.008 & -0.006 \\

\midrule

\multirow{3}{*}{5}
& Video & -0.004 & \underline{-0.002} & -0.010 & \underline{-0.012} & -0.005 \\
& Audio & \textbf{-0.013} & \textbf{-0.005} & \underline{-0.010} & \textbf{-0.022} & \textbf{-0.017} \\
& Text  & \underline{-0.007} & -0.002 & \textbf{-0.012} & -0.002 & \underline{-0.006} \\

\bottomrule
\end{tabular}
\end{subtable}

\end{table}

\newpage
\section{Attention Routing Across Brain Networks}
\label{appendix_attn_routing_networks}

We observe highly consistent routing structures across subjects as well as across both parcel-level and voxel-level prediction settings. Positive correlations between the two backbone configurations are observed across all modalities, although correspondence is generally stronger for visual routing patterns than for audio and language routing. The higher consistency of visual routing may reflect greater stability or representational alignment among pretrained visual backbones relative to audio and language models.


\begin{figure*}[h]
\centering

\begin{subfigure}{0.45\textwidth}
    \centering
    \includegraphics[width=\linewidth]{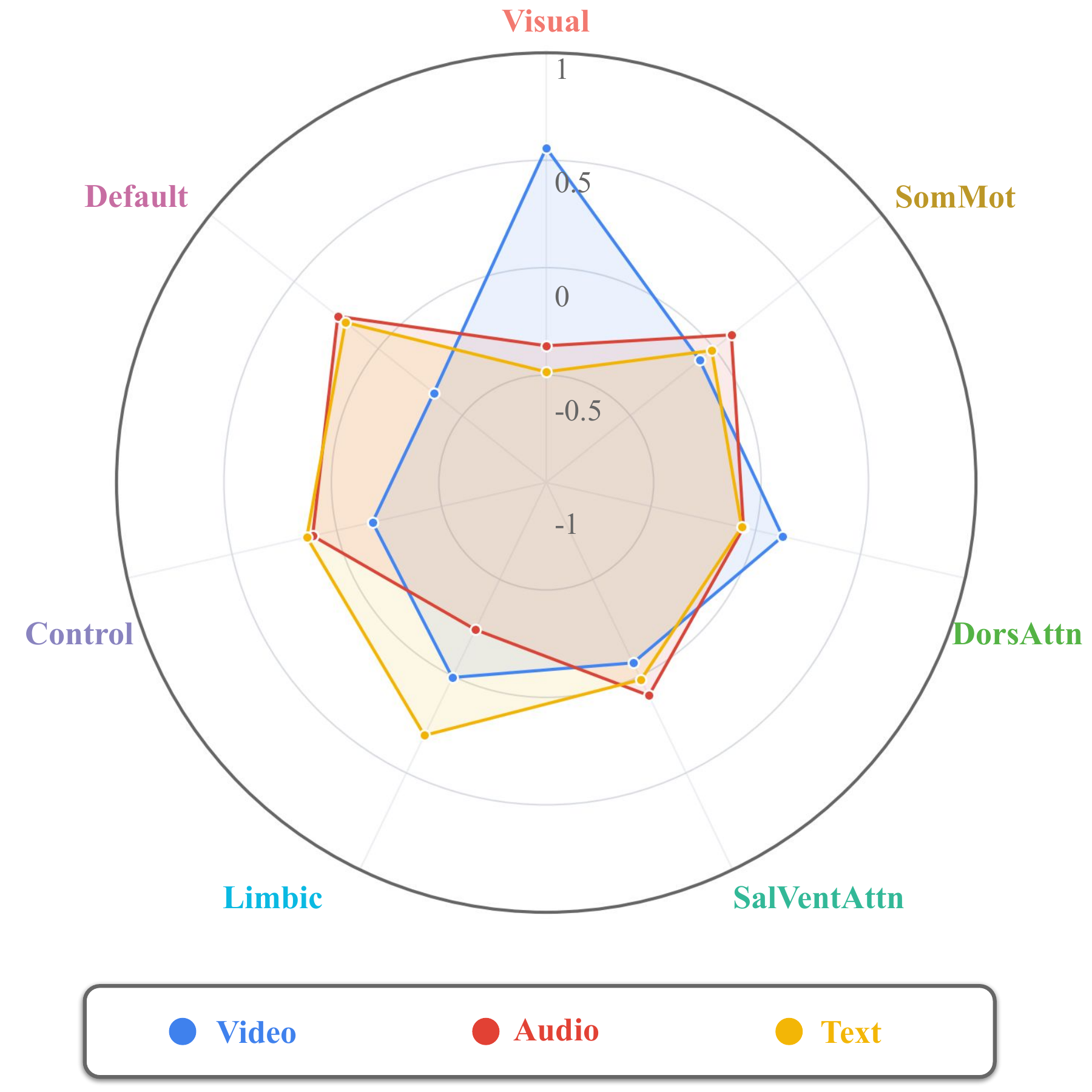}
    \caption{Spatial alignment across brain networks.}
    \label{fig:appendix_spatial_alignment}
\end{subfigure}
\hfill
\begin{subfigure}{0.54\textwidth}
    \centering

    \renewcommand{\arraystretch}{1.35}
    \begin{tabular}{c | c | c}
    \toprule
    \textbf{Modality} & \textbf{Condition} & \textbf{Spearman $\boldsymbol{\rho}$} \\
    \midrule
    \multirow{3}{*}{Video}
    & Backbone & 0.755 $\pm$ 0.075 \\
    & Readout  & 0.775 $\pm$ 0.039 \\
    & Subject  & 0.748 $\pm$ 0.053 \\
    \midrule
    \multirow{3}{*}{Audio}
    & Backbone & 0.193 $\pm$ 0.098 \\
    & Readout  & 0.674 $\pm$ 0.080 \\
    & Subject  & 0.645 $\pm$ 0.103 \\
    \midrule
    \multirow{3}{*}{Text}
    & Backbone & 0.305 $\pm$ 0.107 \\
    & Readout  & 0.673 $\pm$ 0.078 \\
    & Subject  & 0.616 $\pm$ 0.055 \\
    \bottomrule
    \end{tabular}
    \vspace{3pt}
    \caption{Spearman $\boldsymbol{\rho}$ across modalities and conditions.}
    \label{tab:modality_stability}
\end{subfigure}



\caption{
\textbf{(a)} Spatial alignment between routing maps and predefined functional brain networks quantified by the Spearman correlation using a model trained on Subject 1 with the DINO/Whisper/LLaMA configuration. \textbf{(b)} Summary statistics of modality-wise stability (mean $\pm$ std) across the same conditions.
}

\label{fig:combined_similarity_stability}

\end{figure*}

\end{document}